\PassOptionsToPackage{unicode}{hyperref}
\PassOptionsToPackage{hyphens}{url}
\PassOptionsToPackage{dvipsnames,svgnames,x11names}{xcolor}

\documentclass[
  12pt,
  letterpaper,
  12pt]{article}
\usepackage{xcolor}
\usepackage[margin=1in]{geometry}
\usepackage{amsmath,amssymb}
\usepackage{iftex}
\ifPDFTeX
  \usepackage[T1]{fontenc}
  \usepackage[utf8]{inputenc}\DeclareUnicodeCharacter{2212}{\ensuremath{-}}
  \usepackage{textcomp} %
\else %
  \usepackage{unicode-math} %
  \defaultfontfeatures{Scale=MatchLowercase}
  \defaultfontfeatures[\rmfamily]{Ligatures=TeX,Scale=1}
\fi
\usepackage{lmodern}\ifPDFTeX\usepackage{newtxtext}\fi
\ifPDFTeX\else
\fi

\IfFileExists{upquote.sty}{\usepackage{upquote}}{}
\IfFileExists{microtype.sty}{%
  \usepackage[]{microtype}
  \UseMicrotypeSet[protrusion]{basicmath} %
}{}

\makeatletter
\ifx\paragraph\undefined\else
  \let\oldparagraph\paragraph
  \renewcommand{\paragraph}{
    \@ifstar
      \xxxParagraphStar
      \xxxParagraphNoStar
  }
  \newcommand{\xxxParagraphStar}[1]{\oldparagraph*{#1}\mbox{}}
  \newcommand{\xxxParagraphNoStar}[1]{\oldparagraph{#1}\mbox{}}
\fi
\ifx\subparagraph\undefined\else
  \let\oldsubparagraph\subparagraph
  \renewcommand{\subparagraph}{
    \@ifstar
      \xxxSubParagraphStar
      \xxxSubParagraphNoStar
  }
  \newcommand{\xxxSubParagraphStar}[1]{\oldsubparagraph*{#1}\mbox{}}
  \newcommand{\xxxSubParagraphNoStar}[1]{\oldsubparagraph{#1}\mbox{}}
\fi
\makeatother

\usepackage{longtable,booktabs,array}
\usepackage{calc} %

\usepackage{etoolbox}
\makeatletter
\patchcmd\longtable{\par}{\if@noskipsec\mbox{}\fi\par}{}{}
\makeatother

\IfFileExists{footnotehyper.sty}{\usepackage{footnotehyper}}{\usepackage{footnote}}
\makesavenoteenv{longtable}
\usepackage{graphicx}
\makeatletter
\newsavebox\pandoc@box
\newcommand*\pandocbounded[1]{%
  \sbox\pandoc@box{#1}%
  \Gscale@div\@tempa{\textheight}{\dimexpr\ht\pandoc@box+\dp\pandoc@box\relax}%
  \Gscale@div\@tempb{\linewidth}{\wd\pandoc@box}%
  \ifdim\@tempb\p@<\@tempa\p@\let\@tempa\@tempb\fi%
  \ifdim\@tempa\p@<\p@\scalebox{\@tempa}{\usebox\pandoc@box}%
  \else\usebox{\pandoc@box}%
  \fi%
}

\def\fps@figure{htbp}
\makeatother

\NewDocumentCommand\citeproctext{}{}
\NewDocumentCommand\citeproc{mm}{%
  \begingroup\def\citeproctext{#2}\cite{#1}\endgroup}
\makeatletter
 \let\@cite@ofmt\@firstofone
 \def\@biblabel#1{}
 \def\@cite#1#2{{#1\if@tempswa , #2\fi}}
\makeatother
\newlength{\cslhangindent}
\newlength{\csllabelwidth}
\newenvironment{CSLReferences}[2] %
 {\begin{list}{}{%
  \setlength{\itemindent}{0pt}
  \setlength{\leftmargin}{0pt}
  \setlength{\parsep}{0pt}
  \ifodd #1
   \setlength{\leftmargin}{\cslhangindent}
   \setlength{\itemindent}{-1\cslhangindent}
  \fi
  \setlength{\itemsep}{#2\baselineskip}}}
 {\end{list}}
\usepackage{calc}

\providecommand{\tightlist}{%
  \setlength{\itemsep}{0pt}\setlength{\parskip}{0pt}}

\definecolor{apalink}{HTML}{0074D9}

\definecolor{apatext}{HTML}{000000}

\usepackage{setspace}
\usepackage{fancyhdr}
\usepackage{titlesec}
\usepackage{ragged2e}
\usepackage{etoolbox}

\usepackage{orcidlink}

\usepackage{float}

\RaggedRight

\newcommand{\apashorttitle}{}
\newcommand{\setapashorttitle}[1]{\renewcommand{\apashorttitle}{\MakeUppercase{#1}}}

\newcommand{\apaheadsize}{\fontsize{8}{10}\selectfont}

\makeatletter
\newcommand{\apadotfill}{%
  \leavevmode\cleaders\hb@xt@ .3em{\hss.\hss}\hfill\kern\z@}
\makeatother

\fancypagestyle{apafirstpage}{%
  \fancyhf{}%
  }

\fancypagestyle{apajoufirstpage}{%
  \fancyhf{}%
  \fancyfoot[C]{{\apaheadsize\thepage}}}

\newlength{\apajounarrowwidth}
\newsavebox{\apajouimpactbox}

\usepackage{stfloats}
\usepackage{environ}
\newlength{\apajounoteindent}
\newsavebox{\apajounotebox}

\newcommand{\apajounotetext}{%
  \fontsize{9}{11}\selectfont
  \setlength{\JustifyingParindent}{\apajounoteindent}%
  \justifying
  \setlength{\parindent}{\apajounoteindent}}

\newcommand{\apajounoterule}{%
  \noindent\rule{\linewidth}{0.5pt}%
  \par\vspace{\dimexpr0.4em+3pt\relax}}

\NewEnviron{apajounote}{%
  \sbox{\apajounotebox}{%
    \begin{minipage}{\columnwidth}%
      \apajounotetext\BODY
    \end{minipage}}%
  \ifdim\dimexpr\ht\apajounotebox+\dp\apajounotebox\relax>\dimexpr\textheight/3\relax
    \begin{figure*}[b]%
      \apajounoterule
      \apajounotetext\BODY
    \end{figure*}%
  \else
    \begin{figure}[b]%
      \apajounoterule
      \usebox{\apajounotebox}%
    \end{figure}%
  \fi}

\makeatletter
\renewcommand*\l@figure{\@dottedtocline{1}{0em}{0em}}
\let \l@table \l@figure
\makeatother

\makeatletter
\renewcommand*\l@section{\@dottedtocline{1}{0em}{0em}}
\renewcommand*\l@subsection{\@dottedtocline{2}{1.5em}{0em}}
\renewcommand*\l@subsubsection{\@dottedtocline{3}{3em}{0em}}
\makeatother

\newlength{\apamastheadrulewidth}
\newlength{\apalogoheight}
\newsavebox{\apamastheadbox}

\newlength{\apajouparindent}
\makeatletter
\def\@BLTrule{\@@BLTrule()}
\makeatother

\makeatletter
\newtoks\apa@lt@foot
\long\def\apa@lt@firsthead#1\endhead{\apa@lt@head}
\def\apa@lt@head{\apa@lt@grab}
\long\def\apa@lt@grab#1\endlastfoot{\noalign{\global\apa@lt@foot{#1}}}
\newcommand{\apalongtableastabular}{%
  \renewenvironment{longtable}[2][]{%
    \global\apa@lt@foot{}%
    \let\endfirsthead\apa@lt@firsthead
    \let\endhead\apa@lt@head
    \let\endfoot\relax
    \let\endlastfoot\relax
    \begin{tabular}{##2}%
  }{%
    \the\apa@lt@foot
    \end{tabular}%
  }}
\makeatother

\titleformat{\section}[block]
  {\normalfont\bfseries\centering}{}{0pt}{}
\titlespacing{\section}{0pt}{\baselineskip}{0pt}

\titleformat{\subsection}[block]
  {\normalfont\bfseries\raggedright}{}{0pt}{}
\titlespacing{\subsection}{0pt}{\baselineskip}{0pt}

\titleformat{\subsubsection}[block]
  {\normalfont\bfseries\itshape\raggedright}{}{0pt}{}
\titlespacing{\subsubsection}{0pt}{\baselineskip}{0pt}

\titleformat{\paragraph}[runin]
  {\normalfont\bfseries}{}{0pt}{}
\titlespacing{\paragraph}{\parindent}{\baselineskip}{0.5em}

\titleformat{\subparagraph}[runin]
  {\normalfont\bfseries\itshape}{}{0pt}{}
\titlespacing{\subparagraph}{\parindent}{\baselineskip}{0.5em}

\makeatletter
\newcommand{\apajouheadingfont}{%
  \@tempdima=\f@size pt\advance\@tempdima by 1pt
  \@tempdimb=\f@baselineskip\advance\@tempdimb by 1pt
  \edef\apa@headingfont{\noexpand\fontsize{\the\@tempdima}{\the\@tempdimb}}%
  \apa@headingfont\selectfont}
\makeatother

\newcommand{\apatitle}[1]{%
  {\centering\bfseries #1\par}}

\newenvironment{apaauthor}
  {\par\centering}
  {\par}

\newcommand{\apatitlepageheading}[1]{%
  {\centering\bfseries #1\par}}

\newenvironment{apanoindent}
  {\par\setlength{\parindent}{0pt}}
  {\par}

\newcommand{\apafloattitle}[1]{%
  {\par\noindent\bfseries #1\par\nopagebreak}}
\newcommand{\apafloatcaption}[1]{%
  {\par\noindent\itshape\interlinepenalty10000 #1\par\nopagebreak}}

\newsavebox{\apatablekeepbox}
\newlength{\apatablekeepdepth}
\newcommand{\apatablekeep}{%
  \par\setlength{\apatablekeepdepth}{\prevdepth}%
  \setbox\apatablekeepbox\vbox\bgroup\prevdepth\apatablekeepdepth}
\newcommand{\apatablekeepend}{%
  \par\global\apatablekeepdepth\prevdepth\egroup
  \penalty10000
  \ifdim\dimexpr\ht\apatablekeepbox+\dp\apatablekeepbox+3\baselineskip\relax
      >\dimexpr\pagegoal-\pagetotal\relax
    \vfil\penalty-10000
  \fi
  \unvbox\apatablekeepbox
  \prevdepth\apatablekeepdepth}

\newcommand{\apafigureskip}{\vspace{1.2em}}
\newenvironment{apafloatnote}
  {\par\setlength{\parindent}{0pt}\noindent}
  {\par}

\newlength{\apatablenotegap}
\newcommand{\apatablenoteskip}{\par\vspace{\apatablenotegap}}

\makeatletter
\@ifundefined{cslhangindent}{}{\setlength{\cslhangindent}{0.5in}}
\makeatother

\newlength{\apathesisentrysep}
\newcommand{\apathesissingle}{%
  \setlength{\apathesisentrysep}{\baselineskip}%
  \setstretch{1}\selectfont
  \addtolength{\apathesisentrysep}{-\baselineskip}}

\newcommand{\apaquote}{%
  \renewenvironment{quote}
    {\list{}{\leftmargin=0.5in\rightmargin=0pt\parsep=0pt}\item\relax}
    {\endlist}}

\makeatletter
\newcommand{\apathesisreferences}{%
  \@ifundefined{CSLReferences}{}{%
    \apptocmd{\CSLReferences}%
      {\apathesissingle
       \setlength{\itemsep}{\apathesisentrysep}%
       \advance\@outerparskip\apathesisentrysep}{}{}}}
\makeatother

\makeatletter
\newcommand{\apathesisnotes}{%
  \renewcommand\@makefntext[1]{%
    \setlength{\parindent}{0.5in}%
    \indent\@makefnmark\,##1}%
  {\apathesissingle\footnotesize
   \global\footnotesep=\dimexpr 2\baselineskip - \dp\strutbox\relax}}
\makeatother

\makeatletter
\newcommand{\apajouhangindent}{%
  \@ifundefined{cslhangindent}{}{\setlength{\cslhangindent}{\apajouparindent}}}
\makeatother

\usepackage{amssymb}
\usepackage{mathtools}
\usepackage{needspace,placeins}

\usepackage[bottom]{footmisc}
\AtBeginDocument{\interfootnotelinepenalty=10000}

\AtBeginDocument{\hyphenation{dependence indicates differences exposure}}

\AtBeginDocument{\thickmuskip=5mu\relax\medmuskip=4mu minus 2mu\relax}

\newcommand{\indep}{\mathrel{\perp\mkern-10mu\perp}}

\AtBeginEnvironment{longtable}{\singlespacing}

\AtBeginDocument{\counterwithout{definition}{section}%
  \counterwithout{theorem}{section}%
  \counterwithout{proposition}{section}}
\makeatletter
\@ifpackageloaded{float}{}{\usepackage{float}}
\floatstyle{plain}
\@ifundefined{c@chapter}{\newfloat{illustration}{h}{loill}}{\newfloat{illustration}{h}{loill}[chapter]}
\floatname{illustration}{Illustration}

\makeatother
\makeatletter
\@ifpackageloaded{caption}{}{\usepackage{caption}}
\AtBeginDocument{%
\ifdefined\contentsname
  \renewcommand*\contentsname{Table of contents}
\else
  \newcommand\contentsname{Table of contents}
\fi
\ifdefined\listfigurename
  \renewcommand*\listfigurename{List of Figures}
\else
  \newcommand\listfigurename{List of Figures}
\fi
\ifdefined\listtablename
  \renewcommand*\listtablename{List of Tables}
\else
  \newcommand\listtablename{List of Tables}
\fi
\ifdefined\figurename
  \renewcommand*\figurename{Figure}
\else
  \newcommand\figurename{Figure}
\fi
\ifdefined\tablename
  \renewcommand*\tablename{Table}
\else
  \newcommand\tablename{Table}
\fi
}
\@ifpackageloaded{float}{}{\usepackage{float}}
\floatstyle{ruled}
\@ifundefined{c@chapter}{\newfloat{codelisting}{h}{lop}}{\newfloat{codelisting}{h}{lop}[chapter]}
\floatname{codelisting}{Listing}

\usepackage{amsthm}
\theoremstyle{plain}
\newtheorem{proposition}{Proposition}[section]
\theoremstyle{definition}
\newtheorem{definition}{Definition}[section]
\theoremstyle{plain}
\newtheorem{theorem}{Theorem}[section]
\theoremstyle{remark}
\AtBeginDocument{}

\makeatother
\makeatletter
\@ifpackageloaded{caption}{}{\usepackage{caption}}
\@ifpackageloaded{subcaption}{}{\usepackage{subcaption}}
\makeatother
\makeatletter
\AtBeginDocument{%
  \def\apalayout@H{H}%
  \let\apalayout@figure\figure
  \renewcommand{\figure}[1][]{%
    \def\apalayout@pl{#1}%
    \ifx\apalayout@pl\apalayout@H \apalayout@figure[!htbp]%
    \else\ifx\apalayout@pl\@empty \apalayout@figure[!htbp]%
    \else \apalayout@figure[#1]\fi\fi}%
  \let\apalayout@table\table
  \renewcommand{\table}[1][]{%
    \def\apalayout@pl{#1}%
    \ifx\apalayout@pl\apalayout@H \apalayout@table[!htbp]%
    \else\ifx\apalayout@pl\@empty \apalayout@table[!htbp]%
    \else \apalayout@table[#1]\fi\fi}}
\makeatother

\AddToHookNext{env/apaauthor/after}{\clearpage}

\AddToHookNext{cmd/apatitle/before}{\vspace{-\baselineskip}}

\AtBeginDocument{\hyphenation{percentage}}

\AtBeginEnvironment{CSLReferences}{\widowpenalty=10000\relax}
\AtBeginDocument{%
  \titlespacing{\section}{0pt}{0pt}{0pt}
  \titlespacing{\subsection}{0pt}{0pt}{0pt}
  \titlespacing{\subsubsection}{0pt}{0pt}{0pt}
  \titlespacing{\paragraph}{\parindent}{0pt}{0.5em}
  \titlespacing{\subparagraph}{\parindent}{0pt}{0.5em}
  \renewcommand{\apafigureskip}{\vspace{6pt}}
  \setlength{\LTpre}{12pt}
  \setlength{\LTpost}{12pt}

  \setlength{\abovedisplayskip}{6pt plus 2pt minus 2pt}
  \setlength{\belowdisplayskip}{6pt plus 2pt minus 2pt}
  \setlength{\abovedisplayshortskip}{0pt}
  \setlength{\belowdisplayshortskip}{4pt plus 2pt minus 2pt}
  \setlength{\textfloatsep}{18pt plus 4pt minus 2pt}
  \setlength{\intextsep}{18pt plus 4pt minus 2pt}
  \renewcommand{\apafloattitle}[1]{%
    {\par\normalfont\normalsize\doublespacing\noindent\bfseries #1\par\nopagebreak}}%
  \renewcommand{\apafloatcaption}[1]{%
    {\par\normalfont\normalsize\doublespacing\noindent\itshape\interlinepenalty10000 #1\par\nopagebreak}}%
  \renewenvironment{apafloatnote}
    {\par\normalfont\normalsize\small\onehalfspacing\setlength{\parindent}{0pt}\noindent}
    {\par}%
}

\setapashorttitle{PROBABILITY OF MEDIATED SHIFT}
\apaquote
\usepackage{bookmark}
\IfFileExists{xurl.sty}{\usepackage{xurl}}{} %
\makeatletter
\@ifundefined{xmpquote}{}{}
\makeatother
\hypersetup{
  colorlinks=true,
  linkcolor={apalink},
  filecolor={apalink},
  citecolor={apalink},
  urlcolor={apalink},
  pdfcreator={LaTeX via pandoc}}

\author{Davood Tofighi}
\date{}
\begin{document}

\vspace*{3\baselineskip}

\apatitle{

Quantifying the Mechanism: The Probability of Mediated Shift as a
Measure of Stochastic Superiority and Scale-Free Effect Size

}

\begin{apaauthor}

\hfill\break

Davood Tofighi

Department of Mathematics and Statistics, University of New Mexico

\par\vspace{\baselineskip}Preprint, version 2. This manuscript has not been peer reviewed.

\end{apaauthor}

\apatitlepageheading{

Author Note

}

Davood Tofighi \orcidlink{0000-0001-8523-7776}
\url{https://orcid.org/0000-0001-8523-7776}

This article reports methodological development, a simulation study, and
two data reanalyses. No participants were recruited, and no
preregistration was filed. The \texttt{RMediation} R package and the
Figshare collection (\citeproc{ref-tofighi2026collection}{Tofighi,
2026b}) include the Imagery data. Researchers must obtain the JOBS II
trial data separately as described in the supplement. See
\hyperref[sec-transparency]{Transparency and Openness} for access to the
archived code and simulation results. The present article shows when the
probability of mediated shift (\(P_{med}\)) adds information beyond the
natural indirect effect, develops sensitivity analyses for
mediator--outcome confounding and cross-world dependence, adapts
model-based constrained optimization to construct likelihood-ratio
confidence intervals within \([0,1]\), evaluates finite-sample
performance by simulation, and illustrates \(P_{med}\) in two empirical
studies, one of which also examines how outcome scaling and
dichotomization affect interpretation. A related manuscript by the
author (\citeproc{ref-tofighi2026mediatedshift}{Tofighi, 2026d}) is
under review at another journal; results drawn from that manuscript are
cited where they are used. The first version of this preprint was posted to
arXiv on December 19, 2026 (\url{https://arxiv.org/abs/2612.31939}). The
author declares no conflicts of interest with respect to the authorship
or publication of this article. This research received no specific grant
from any funding agency in the public, commercial, or not-for-profit
sectors. The author developed the methodological framework, derived and
verified the results, and interpreted the findings. Under the author's
direction, Codex Sol (\citeproc{ref-openai2026codex}{OpenAI, 2026}) and
Claude Code (\citeproc{ref-anthropic2026claude}{Anthropic, 2026})
assisted with R programming, numerical checks, and writing and editing
selected passages for clarity and readability. The author reviewed all
AI-assisted work and takes full~responsibility~for~the~manuscript.

Correspondence concerning this article should be addressed to Davood
Tofighi, Department of Mathematics and Statistics, University of New
Mexico, Albuquerque, New Mexico 87106, USA, Email:
\href{mailto:dtofighi@unm.edu}{\nolinkurl{dtofighi@unm.edu}}

\clearpage

\apatitlepageheading{

Abstract

}

\begin{apanoindent}

Can a treatment improve memory on average through imagery even when
losses in recall are more common than gains? The natural indirect effect
(NIE) describes the average mediated change yet can leave shift
direction undetermined. We propose reporting the probability of mediated
shift (\(P_{med}\)) alongside the NIE to indicate whether gains are more
common than losses. Holding treatment fixed, we compare each person's
potential outcomes under treatment and control mediator values.
\(P_{med}\) equals \(\Pr(\text{gain}) + 0.5\,\Pr(\text{tie})\). For
binary outcomes, the risk-difference NIE for a favorable response
determines \(P_{med}\). For outcomes with three or more ordered values,
we show that identical NIEs can conceal opposite patterns of gains and
losses. Building on sufficient conditions for identification, we
estimate \(P_{med}\) by g-computation. For an additive linear
single-mediator model with normally distributed errors, we adapt
model-based constrained optimization for likelihood-ratio intervals
within \([0,1]\). We assessed bias, interval width, and coverage by
simulation. When mediator--outcome slopes varied across individuals,
95\% likelihood-ratio confidence intervals had coverage below 95\% at
all five sample sizes (92.45\%--94.75\%). In a memory experiment, we
assessed sensitivity to unmeasured mediator--outcome confounding.
Separately, we varied how we paired potential imagery ratings and recall
scores, preserving imagery distributions by group and recall
distributions by rating. Under jointly normal pairings, the estimated
NIE of 2.12 words implied more gains than losses. With other pairings,
losses could outnumber gains at the same NIE. We provide
\texttt{probmed}, an open-source R package for estimating \(P_{med}\)
and constructing confidence intervals.

\end{apanoindent}

\clearpage

\apatitlepageheading{

Translational Abstract

}

\begin{apanoindent}

Suppose an intervention improves recall by one word on average through a
change in how students study. Every student could recall one additional
word. Alternatively, one student in five could recall five additional
words and the remaining four students could recall the same number as
before. The average improvement is the same in both cases. How can we
distinguish uniform improvement from concentrated improvement? We
compare two potential outcomes for each student, with the student
receiving the intervention in both cases. We compare recall under the
study habits the student would adopt with the intervention and under the
study habits the student would adopt without the intervention. We score
an improvement as one, a decline as zero, and a tie as one half. The
average score, the probability of mediated shift, is 1 in the first
example and 0.60 in the second. In a memory experiment, we estimated the
probability of mediated shift as 0.68 for the number of words recalled,
under untestable assumptions, including one about pairing each student's
two outcomes. When we classified recall as high or low using the sample
median, the estimate decreased to 0.63 under the same statistical model.
Grouping distinct recall scores into two categories created ties and
changed the probability of mediated shift. A separate analysis using
logistic regression also gave an estimate of 0.63. We provide free
software to estimate the probability of mediated shift and a confidence
interval, and we illustrate how the estimate changes when we vary the
identifying assumptions.

\end{apanoindent}


\clearpage

\apatitle{

Quantifying the Mechanism: The Probability of Mediated Shift as a
Measure of Stochastic Superiority and Scale-Free Effect Size

}

Mediation analysis investigates how an intervention affects an outcome
through an intermediate variable. The natural indirect effect (NIE)
summarizes the average outcome shift through that variable
(\citeproc{ref-imai2010}{Imai et al., 2010};
\citeproc{ref-mackinnon2007}{MacKinnon et al., 2007};
\citeproc{ref-pearl2001}{Pearl, 2001}; \citeproc{ref-robins1992}{Robins
\& Greenland, 1992}). Consider an anxiety intervention evaluated on a
continuous improvement scale on which higher scores indicate greater
benefit: the NIE equals one unit whether every participant gains one
unit through the mediator or one in five gains five units while the
other four experience no mediated change. The NIE alone therefore
conveys average magnitude without indicating how probable a favorable
mediated shift is, or whether a positive average conceals unfavorable
shifts for some individuals (a limitation recognized for total treatment
effects; \citeproc{ref-gadbury2000unittreatment}{Gadbury \& Iyer,
2000}).

Like other measures based on averages, the NIE also depends on the
outcome scale. When the treatment contrast is clear and the outcome is
measured on a cardinal scale with practically meaningful units (such as
dollars or days absent),\footnote{A cardinal scale permits comparisons
  of numerical magnitudes. An ordered scale permits comparisons of which
  outcome is more favorable.} the NIE can serve as an interpretable
unstandardized effect size (\citeproc{ref-preacher2011}{Preacher \&
Kelley, 2011}) informing decisions about average raw change. Without
such units, the practical importance of the NIE is difficult to judge.
Rescaling the outcome also changes the NIE, and comparisons across
scales must account for the rescaling. In a classroom memory experiment
on imagery rehearsal and word recall (the Imagery experiment, analyzed
in \hyperref[sec-empirical]{Empirical Illustration}), refitting the
outcome model across strictly increasing Box--Cox power scales changes
the estimated NIE by three orders of magnitude. With a continuous
mediator and a binary outcome, the NIE can be expressed as a risk
difference, risk ratio, or odds ratio. Under causal identification
assumptions, a correctly specified linear mediator model with normally
distributed errors of constant variance and a logistic outcome model
yield a closed-form approximation to the NIE on the odds ratio scale
when the outcome is rare across mediator values
(\citeproc{ref-vanderweele2010}{VanderWeele \& Vansteelandt, 2010}).
Because odds ratios are \emph{noncollapsible}, the stratum-specific and
marginal NIEs on the odds ratio scale can differ even without
confounding when derived from the same model
(\citeproc{ref-daniel2021}{Daniel et al., 2021};
\citeproc{ref-greenland1999}{Greenland et al., 1999};
\citeproc{ref-vanderweele2010}{VanderWeele \& Vansteelandt, 2010}).

\begingroup\spaceskip=.25em plus .13em minus .10em\pretolerance=-1\tolerance=5000

The standardized indirect effect and the proportion mediated remove
outcome units, yet each has distinct limitations. In two simulated
binary mechanisms, applying different cutoffs to the same latent outcome
changed the risk-difference NIE, the outcome standard deviation
\(\sqrt{p(1-p)}\) (marginal prevalence \(p\)), and the standardized
effects (Supplementary Figure S4). The proportion mediated, the ratio of
the indirect to the total effect, becomes numerically unstable as the
total effect approaches zero and can exceed one under inconsistent
mediation, when direct and indirect effects have opposite signs
(\citeproc{ref-shrout2002}{Shrout \& Bolger, 2002}). For outcomes with
three or more ordered values, neither alternative generally determines
whether favorable mediated shifts outnumber unfavorable
ones.\looseness=-1\par\endgroup

To quantify shift direction alongside average magnitude, we developed
the probability of mediated shift, \(P_{med}\)
(\citeproc{ref-tofighi2026mediatedshift}{Tofighi, 2026d}). For each
person, we hold treatment at \(X=1\) and compare potential outcomes
under the mediator values arising under treatment and control. A
favorable comparison (a gain) scores one, an unfavorable comparison (a
loss) zero, and a tie (no mediated shift) one half; \(P_{med}\) is the
population mean of these scores, a tie-adjusted measure of stochastic
superiority complementing the NIE. In the anxiety example, \(P_{med}=1\)
under uniform improvement and \(P_{med}=0.6\) under concentrated
improvement, combining a 0.2 probability of a favorable shift with half
credit for a 0.8 probability of no mediated change. Only when ties have
probability zero does \(P_{med}\) equal the proportion benefiting.

The Gaussian mechanisms in
\hyperref[fig-overlapping-dist]{Figure~\ref*{fig-overlapping-dist}}
extend this comparison to continuous mediated shifts: both have an NIE
of one unit, yet they differ in shift variability. Under cross-world
coupling independence (Assumption A5, stated in
\hyperref[sec-identification]{Identification}), \(P_{med}\) equals 0.75
for the less variable mechanism and 0.55 for the more variable
mechanism; because continuous Gaussian shifts have no ties, each value
also equals the probability of a favorable shift. Unlike the NIE,
\(P_{med}\) can depend on cross-world pairing: altering the dependence
structure between the two potential outcomes can change \(P_{med}\)
without changing the NIE.

\protect\phantomsection\label{cell-fig-overlapping-dist}
\begin{figure}[!htb]

\setcounter{figure}{0}

\refstepcounter{figure}%
\makeatletter\def\@currentlabel{1}\makeatother%
\label{fig-overlapping-dist}

\apafloattitle{Figure 1}

\apafloatcaption{Two Mechanisms With the Same NIE Yield Different
Probabilities of Mediated Shift}

\apafigureskip

\addcontentsline{lof}{figure}{Figure 1. Two Mechanisms With the Same NIE
Yield Different Probabilities of Mediated Shift}

\pandocbounded{\includegraphics[keepaspectratio]{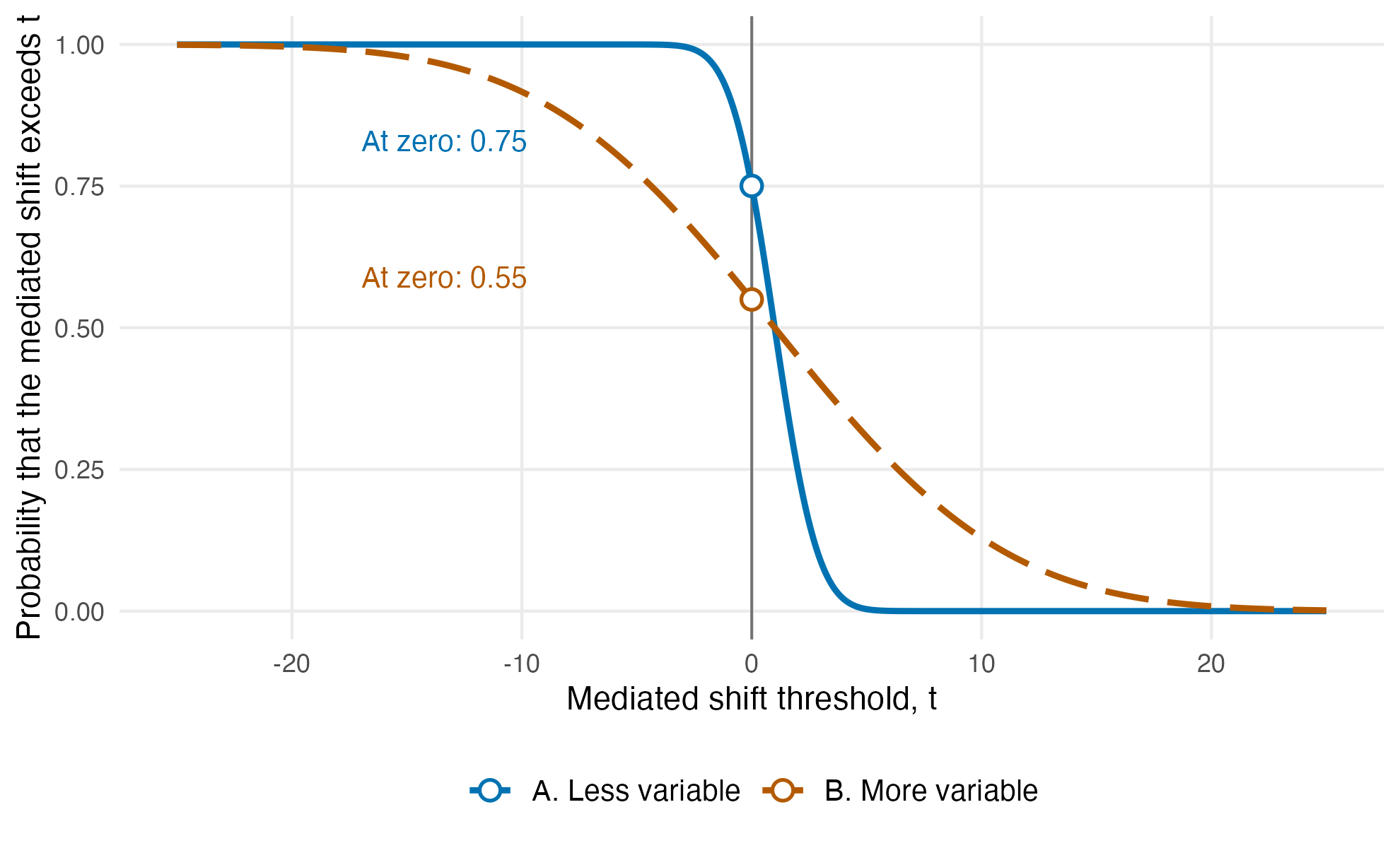}}

\begin{apafloatnote}

\emph{Note}. Each~curve gives the probability that the mediated shift
\(D = Y(1,M(1)) - Y(1,M(0))\) (the difference between potential outcomes
at \(X=1\) under treated and control mediator values) exceeds a
threshold \(t\) under Assumption A5 (cross-world coupling independence).
Both Gaussian mechanisms have an NIE of one unit and differ only in
shift variability. Because neither mechanism produces ties with positive
probability, the height of each curve at \(t = 0\) (vertical line)
equals \(P_{med}\): 0.75 (less variable) and 0.55 (more variable). If
each person's mediator and outcome errors were identical in both worlds,
every shift would equal one unit and \(P_{med}\) would equal 1 under
both mechanisms.

\end{apafloatnote}

\end{figure}

Beyond capturing shift direction, \(P_{med}\) avoids several limitations
of existing measures. It is defined for any ordered outcome (i.e., an
outcome with values ordered from less to more favorable, including
continuous, count, ordinal, and binary outcomes), bounded between zero
and one, invariant to strictly increasing transformations of the outcome
(\hyperref[thm-invariance]{Theorem~\ref*{thm-invariance}}), and
\emph{collapsible} across covariate strata. Because the estimand
compares outcome values rather than model coefficients, it does not
depend on the coefficient scale of a fitted model. \(P_{med}\) averages
scores between zero and one rather than dividing by the total effect,
and therefore remains within \([0,1]\) even under inconsistent
mediation. Dichotomization and other forms of outcome coarsening are not
strictly increasing transformations because they assign the same value
to distinct outcome values.
\hyperref[thm-invariance]{Theorem~\ref*{thm-invariance}} therefore does
not guarantee invariance to coarsening or to changes in dichotomization
threshold or prevalence. Reporting the NIE alongside \(P_{med}\) thus
combines average magnitude with a tie-adjusted summary of shift
direction in the population.

In this article, we determine when reporting \(P_{med}\) alongside the
NIE changes mediation interpretation and develop inference and
sensitivity analyses for practice. We make five contributions. First,
using the binary identity and coupling results in Tofighi
(\citeproc{ref-tofighi2026mediatedshift}{2026d}), we characterize when
shift direction adds information beyond average magnitude: for binary
outcomes, the risk-difference NIE determines \(P_{med}\), whereas with
three or more ordered values, identical NIEs can accompany different
values of \(P_{med}\). Second, building on the identification conditions
and Gaussian formulas in Tofighi
(\citeproc{ref-tofighi2026mediatedshift}{2026d}), we analyze unmeasured
mediator--outcome confounding and departures from cross-world coupling
independence (A5) separately. Allowing for confounding can change the
estimated distributions of the potential outcomes and hence the NIE,
whereas departures from A5 change only how the outcomes are paired and
hence can change only \(P_{med}\).

\begingroup\spaceskip=.25em plus .13em minus .10em\pretolerance=-1\tolerance=5000

Third, we adapt model-based constrained optimization (MBCO;
\citeproc{ref-tofighi2020}{Tofighi \& Kelley, 2020}) to construct
likelihood-ratio confidence intervals within \([0,1]\) without
truncation for the additive single-mediator model with normally
distributed errors; for point estimation, we use the g-computation
estimator of Tofighi
(\citeproc{ref-tofighi2026mediatedshift}{2026d}).\footnote{For
  g-computation, we draw mediator and outcome values from the fitted
  conditional distributions. Cross-world coupling independence
  (\hyperref[asm-a5]{A5}) remains an assumption.} Fourth, we evaluate
estimator bias across seven simulated mechanisms and MBCO coverage
across the continuous outcome conditions, with closed-form follow-up
simulations diagnosing misspecification under heterogeneous slopes and
Monte Carlo error in bootstrap resamples. Fifth, we provide the
open-source R package \texttt{probmed} (\citeproc{ref-probmed}{Tofighi,
2026c}) for estimating \(P_{med}\) and constructing confidence
intervals. We illustrate model specification and sensitivity analyses in
the Imagery experiment and the JOBS II job-search intervention trial. In
the Imagery experiment, we also compare MBCO and parametric bootstrap
intervals and assess how the outcome scale and median dichotomization
affect the estimated NIE and \(P_{med}\).\looseness=-1\par\endgroup

\section{Existing Approaches to Mediation Effect
Sizes}\label{existing-approaches-to-mediation-effect-sizes}

\begingroup\spaceskip=.25em plus .13em minus .10em\pretolerance=-1\tolerance=5000

The NIE expresses average mediated change on a specified outcome scale
(\citeproc{ref-mackinnon2007}{MacKinnon et al., 2007};
\citeproc{ref-vanderweele2015}{VanderWeele, 2015}). To facilitate
interpretation and comparison across scales, researchers have proposed
alternative effect-size measures. The proportion mediated has the
instability and range limitations noted in the Introduction
(\citeproc{ref-shrout2002}{Shrout \& Bolger, 2002}). A completely
standardized indirect effect is invariant to positive linear rescaling
of the predictor and outcome. Changing a dichotomization threshold can
alter the risk-difference NIE, the outcome standard deviation, and the
standardized effects (Supplementary Figure S4). Dichotomization can also
change \(P_{med}\) by assigning the same value to previously distinct
outcomes.\looseness=-1\par\endgroup

For continuous outcomes, Preacher and Kelley
(\citeproc{ref-preacher2011}{2011}) proposed \(\kappa^{2}\) as the
indirect effect relative to a proposed maximum, and Wen and Fan
(\citeproc{ref-wen2015}{2015}) showed that the normalization can cause
the measure to decrease as the indirect effect increases. Lachowicz et
al. (\citeproc{ref-lachowicz2018}{2018}) proposed upsilon
(\(\upsilon\)), the squared standardized indirect effect in a
three-variable linear mediation model (Supplementary Appendix E). The
bias-adjusted estimator for upsilon can give negative estimates even
though the population measure is nonnegative.

\begingroup\spaceskip=.25em plus .13em minus .10em\pretolerance=-1\tolerance=5000

For binary outcomes, the interpretation of an indirect effect depends on
whether researchers express the effect as a risk difference, risk ratio,
or odds ratio (\citeproc{ref-vanderweele2010}{VanderWeele \&
Vansteelandt, 2010}). The proportion eliminated, for example, can differ
between the risk-difference and excess-relative-risk scales
(\citeproc{ref-suzuki2014}{Suzuki et al., 2014}). Odds ratios are also
noncollapsible (\citeproc{ref-daniel2021}{Daniel et al., 2021};
\citeproc{ref-greenland1999}{Greenland et al., 1999};
\citeproc{ref-vanderweele2010}{VanderWeele \& Vansteelandt, 2010}),
whereas \(P_{med}\) is collapsible across covariate strata. The overall
probability of mediated shift is the weighted average of the
stratum-specific probabilities, with weights given by the proportions of
the target population in the strata.
\hyperref[tbl-landscape]{Table~\ref*{tbl-landscape}} summarizes the
moment and ratio measures alongside the probability-based measures
reviewed next.\looseness=-1\par\endgroup

\newpage
\begingroup\setlength{\tabcolsep}{3pt}\setlength{\LTpre}{0pt}\setlength{\LTpost}{0pt}

\par\addvspace{\baselineskip}\begingroup

\apatablekeep

\setcounter{table}{0}

\refstepcounter{table}%
\makeatletter\def\@currentlabel{1}\makeatother%
\label{tbl-landscape}

\apafloattitle{Table 1}

\apafloatcaption{Mediation Effect-Size Measures Compared}

\addcontentsline{lot}{table}{Table 1. Mediation Effect-Size Measures
Compared}

\apatablekeepend

{\def\LTcaptype{none} %
\begin{longtable}[]{@{}
  >{\raggedright\arraybackslash}p{(\linewidth - 4\tabcolsep) * \real{0.2000}}
  >{\raggedright\arraybackslash}p{(\linewidth - 4\tabcolsep) * \real{0.2800}}
  >{\raggedright\arraybackslash}p{(\linewidth - 4\tabcolsep) * \real{0.5200}}@{}}
\toprule\noalign{}
\begin{minipage}[b]{\linewidth}\raggedright
Measure
\end{minipage} & \begin{minipage}[b]{\linewidth}\raggedright
Applies to
\end{minipage} & \begin{minipage}[b]{\linewidth}\raggedright
Interpretation or limitation
\end{minipage} \\
\midrule\noalign{}
\endhead
\bottomrule\noalign{}
\endlastfoot
Natural indirect effect (NIE) & Numerical outcomes with well-defined
mean contrasts & Average mediated change; does not determine the
probabilities of favorable and unfavorable changes \\
Proportion mediated (PM) & Continuous or binary outcomes, on a specified
effect scale & Indirect effect relative to the total effect; unstable
when the total effect approaches zero \\
\(\kappa^{2}\) & Continuous outcomes & Indirect effect relative to a
proposed maximum; can decrease as the indirect effect increases \\
Upsilon (\(\upsilon\)) & Continuous outcomes and, in the present study,
binary outcomes through linear projection (Supplementary Appendix E). &
Squared standardized indirect effect in a three-variable linear
mediation model \\
Excess relative risk due to mediation & Binary outcomes & Contribution
of mediation to excess relative risk \\
Proportion eliminated & Binary outcomes & Proportion of the effect
removed by fixing the mediator; depends on the effect scale \\
Probability of necessity & Binary outcomes & Causal attribution among
exposed individuals with the outcome \\
Natural indirect probability of necessity and sufficiency & Continuous
or discrete ordered outcomes & Attribution through mediation for a
specified outcome threshold \\
Probability of superiority (\(A\)) & Ordered outcomes in two groups &
Probability that an outcome in one group exceeds an outcome in the
other, plus half the probability of a tie; compares different people \\
\(P_{med}\) & Ordered outcomes & Probability of a favorable mediated
shift plus half the probability of a tie; compares the same person's two
potential outcomes; does not describe the magnitude of change or
separate gains from ties; with three or more ordered values, point
identification generally requires an untestable assumption about
cross-world pairing \\
\end{longtable}
}

\apatablenoteskip

\begin{apafloatnote}

\emph{Note}. The~\emph{Applies to} column gives the outcomes for which
each measure is defined, not the outcomes that current software
supports. The measures answer different questions and are not
interchangeable. For a binary outcome with \(1\) favorable,
\(P_{med} = \tfrac12 + \tfrac12\,\psi_{\mathrm{NIE,RD}}\), where
\(\psi_{\mathrm{NIE,RD}}\) is the risk-difference NIE at the same
treatment level.

\end{apafloatnote}

\par\endgroup\addvspace{\baselineskip}

\endgroup

Probability-based effect sizes differ in which outcomes enter the
comparison. The common-language effect size compares two independently
drawn people, one from each group (\citeproc{ref-mcgraw1992}{McGraw \&
Wong, 1992}). The measure of stochastic superiority \(A\) gives ties
half credit (\citeproc{ref-vargha2000}{Vargha \& Delaney, 2000}). Both
measures depend on the two marginal distributions and are invariant to
strictly increasing transformations.

Causal probabilities instead compare potential outcomes for the same
individual. The marginal distributions alone do not in general determine
how the two outcomes are paired. The probability of necessity quantifies
whether the outcome would have been absent without exposure among
exposed individuals who experienced the outcome
(\citeproc{ref-tian2000}{Tian \& Pearl, 2000}). For binary exposure,
mediator, and outcome variables, Rubinstein et al.
(\citeproc{ref-rubinstein2025}{2025}) extended attribution to direct and
indirect pathways and identified the pathway probabilities under
exchangeability, positivity, consistency, cross-world independence, and
monotonicity. Under monotonicity, treatment does not prevent the adverse
outcome at either mediator value, the mediator does not prevent the
adverse outcome under treatment, and treatment does not lower the
mediator. Kawakami and Tian (\citeproc{ref-kawakami2025}{2025}) defined
pathway-specific probabilities of necessity and sufficiency for ordered
outcomes using an outcome threshold and a monotonicity restriction on
how outcomes depend on unobserved errors. For total causal effects, Fay
et al. (\citeproc{ref-fay2018wmw}{2018}) compared the same person's
potential outcomes under treatment and control, giving ties half credit.
We extend the same-person comparison to mediation by holding treatment
fixed and varying the mediator between the treated and control potential
values (\citeproc{ref-tofighi2026mediatedshift}{Tofighi, 2026d}). The
comparison requires no outcome threshold.

\section{The Probability of Mediated
Shift}\label{the-probability-of-mediated-shift}

\subsection{Potential-Outcomes
Notation}\label{potential-outcomes-notation}

\begingroup\spaceskip=.25em plus .13em minus .10em\pretolerance=-1\tolerance=5000

We work within the potential-outcomes framework for causal mediation
(\citeproc{ref-pearl2001}{Pearl, 2001}; \citeproc{ref-robins1992}{Robins
\& Greenland, 1992}; \citeproc{ref-vanderweele2015}{VanderWeele, 2015}).
Write \(X\) for treatment, \(M\) for the mediator, \(Y\) for the
outcome, and \(C\) for measured pretreatment covariates. Let \(Y(x, m)\)
denote the outcome that would arise if treatment were set to \(X = x\)
and the mediator to \(M = m\), and let \(M(x)\) denote the mediator
under \(X = x\). The nested potential outcome \(Y(x, M(x'))\) is the
outcome under treatment \(x\) with the mediator at the value \(M\)
\emph{would have taken} under \(x'\). The comparison of \(Y(1, M(1))\)
with \(Y(1, M(0))\) is \emph{cross-world}. Both outcomes are defined
with treatment fixed at 1. The first uses the person's mediator value
under treatment, whereas the second uses the same person's mediator
value under control. When the two mediator values differ, the person
cannot realize both nested outcomes in a single instance. When the
mediator values are equal, the two nested outcomes coincide. We write
\(Y_1 = Y(1, M(1))\) and \(Y_0 = Y(1, M(0))\) for the two nested
outcomes at \(X = 1\). The subscripts in \(Y_1\) and \(Y_0\) indicate
whether the mediator takes the potential value under treatment or
control. Treatment is held at \(X = 1\) in both nested outcomes, whereas
the total-effect outcomes \(Y(1)\) and \(Y(0)\) compare treatment with
control. VanderWeele (\citeproc{ref-vanderweele2015}{2015}) writes the
nested outcomes as \(Y_{1M_1}\) and \(Y_{1M_0}\) and reserves \(Y_1\)
and \(Y_0\) for \(Y(1)\) and \(Y(0)\). We write
\(\psi_{\mathrm{NIE}}(x)\) for the natural indirect effect and
\(P_{med}(x)\) for the probability of mediated shift with treatment held
at \(x\). We omit the argument when treatment is held at 1. The NIE
isolates the mediation pathway by fixing treatment and varying only the
mediator,\looseness=-1\par\endgroup

\begin{equation}\protect\phantomsection\label{eq-nie}{
\psi_{\mathrm{NIE}} = \mathbb{E}\left[Y(1, M(1)) - Y(1, M(0))\right],
}\end{equation} whereas the natural direct effect (NDE) fixes the
mediator at the control value \(M(0)\) and varies treatment,
\(\psi_{\mathrm{NDE}} = \mathbb{E}[Y(1, M(0)) - Y(0, M(0))]\). The sum
of the NDE and NIE is the total effect,
\(\psi_{\mathrm{TE}} = \mathbb{E}[Y(1, M(1)) - Y(0, M(0))] = \psi_{\mathrm{NDE}} + \psi_{\mathrm{NIE}}\)
(\citeproc{ref-pearl2001}{Pearl, 2001};
\citeproc{ref-vanderweele2015}{VanderWeele, 2015}). The supplementary
materials give the full notation table.

\subsection{A Formal Definition}\label{a-formal-definition}

\begin{definition}[Probability of Mediated
Shift]\protect\hypertarget{def-pmed}{}\label{def-pmed}

Let \(D = Y_1 - Y_0\) be the mediated shift of a randomly chosen
individual, with the outcome coded by real numbers that preserve the
outcome order. Then

\begin{equation}\protect\phantomsection\label{eq-pmed}{
P_{med} = \Pr(D > 0) + \tfrac12\, \Pr(D = 0).
}\end{equation}

\end{definition}

\begingroup\spaceskip=.25em plus .13em minus .10em\pretolerance=-1\tolerance=5000

We orient outcomes with larger values indicating benefit; thus \(D > 0\)
indicates a beneficial shift. For an outcome on which lower values are
preferable (e.g., an anxiety score), applying \(P_{med}\) to \(-Y\)
gives \(1 - P_{med}\) (Remark to Theorem 1, Supplementary Appendix A).
Substantively, \(P_{med}\) is the tie-adjusted probability of a
favorable mediated shift as the mediator moves from the control value
\(M(0)\) to the treated value \(M(1)\), with treatment held at
\(X = 1\). Giving ties half credit follows the standard convention for
effect sizes based on the probability of superiority
(\citeproc{ref-vargha2000}{Vargha \& Delaney, 2000}). When \(D\) has no
probability mass at zero, the tie term vanishes, and
\(P_{med} = \Pr(D > 0)\) is the proportion benefiting, the pathway
counterpart of the \emph{probability of benefit} for the total effect.
Because \(P_{med} = \tfrac12 + \tfrac12\{\Pr(D > 0) - \Pr(D < 0)\}\),
\(P_{med}\) equals \(0.5\) when favorable and unfavorable mediated
shifts have equal probabilities. If the two nested outcomes tie for
every individual, both probabilities equal zero. Values approaching
\(1\) characterize a mechanism that benefits nearly
everyone.\looseness=-1\par\endgroup

\hyperref[def-pmed]{Definition~\ref*{def-pmed}} requires only two
elements: the joint distribution of the cross-world pair and an order on
the outcome values. To express \(P_{med}\) as an integral, let
\(\mathbb{I}(\cdot)\) be the indicator function and define, for a value
\(y_1\) of \(Y_1\) and a value \(y_0\) of \(Y_0\), the tie-adjusted
score

\begin{equation}\protect\phantomsection\label{eq-score}{
s(y_1, y_0) = \mathbb{I}(y_1 > y_0) + \tfrac12\,\mathbb{I}(y_1 = y_0),
}\end{equation} which equals \(1\) when \(y_1 > y_0\), \(\tfrac12\) when
\(y_1 = y_0\), and \(0\) when \(y_1 < y_0\). Write \(F\) for the joint
cumulative distribution function of \((Y_1, Y_0)\). Then
\(P_{med} = \iint s(y_1, y_0)\,\mathrm{d}F(y_1, y_0)\) is the expected
score of the cross-world pair. The joint distribution can assign
positive probability to ties even with continuous margins. The score
requires an ordering. For nominal categories, imposing an order changes
the question.

\subsection{How Much Versus How Many: Complementarity With the
NIE}\label{how-much-versus-how-many-complementarity-with-the-nie}

The NIE fixes only the difference between the means of the two nested
outcomes, \(\mathbb{E}(Y_1) - \mathbb{E}(Y_0)\). In two cases, the NIE
alone is sufficient to compute \(P_{med}\). When every person has the
same mediated shift, \(P_{med}\) depends on the NIE only through the
sign of the NIE: a uniform positive shift gives \(P_{med} = 1\), a
uniform negative shift \(0\), and no shift \(0.5\). For a binary outcome
coded 1 for a favorable response and 0 otherwise, the tie-adjusted score
equals \(\tfrac12+\tfrac12(y_1-y_0)\). Taking expectations gives
\(P_{med} = \tfrac12 + \tfrac12\,\psi_{\mathrm{NIE,RD}}\) for every
pairing of the two nested outcomes (``Binary Outcome Identity,''
Supplementary Appendix I).

\begingroup\spaceskip=.25em plus .13em minus .10em\pretolerance=-1\tolerance=5000

Outside constant mediated shifts and binary outcomes, populations with
the same NIE can differ in \(P_{med}\) when mediated shifts vary across
people. With three or more ordered values, changing how outcomes are
paired can change \(P_{med}\) even with both marginal distributions
fixed (Supplementary Appendix I). For example, suppose the mediated
shift \(D\) is normally distributed. Let \(\sigma_D>0\) denote the
standard deviation of individual mediated shifts in the population and
\(\Phi\) the standard normal cumulative distribution function. Then
\(P_{med}=\Phi(\psi_{\mathrm{NIE}}/\sigma_D)\). For a fixed positive
NIE, a larger \(\sigma_D\) implies a lower probability of a favorable
shift. For a fixed negative NIE, a larger \(\sigma_D\) implies a higher
probability. In either case, the probability approaches \(0.5\) as
\(\sigma_D\) increases. \hyperref[tbl-nie]{Table~\ref*{tbl-nie}}
illustrates how three populations with the same NIE of 5 outcome units
can differ in the probability of mediated shift. In Population C, one
person in four gains 26 units and the other three lose 2 units each. The
average gain is 5 units, yet losses are three times as common as
gains.\looseness=-1\par\endgroup

\begin{table}[!tp]
\begingroup

\noindent\begin{minipage}{\linewidth}\apalongtableastabular

\apatablekeep

\setcounter{table}{1}

\refstepcounter{table}%
\makeatletter\def\@currentlabel{2}\makeatother%
\label{tbl-nie}

\apafloattitle{Table 2}

\apafloatcaption{Three Populations With the Same Natural Indirect Effect
(5 Units) and Different Values of \(P_{med}\)}

\addcontentsline{lot}{table}{Table 2. Three Populations With the Same
Natural Indirect Effect (5 Units) and Different Values of \(P_{med}\)}

\apatablekeepend

{\def\LTcaptype{none} %
\begin{longtable}[]{@{}
  >{\raggedright\arraybackslash}p{(\linewidth - 12\tabcolsep) * \real{0.1519}}
  >{\raggedleft\arraybackslash}p{(\linewidth - 12\tabcolsep) * \real{0.0759}}
  >{\raggedleft\arraybackslash}p{(\linewidth - 12\tabcolsep) * \real{0.0759}}
  >{\raggedleft\arraybackslash}p{(\linewidth - 12\tabcolsep) * \real{0.2532}}
  >{\raggedleft\arraybackslash}p{(\linewidth - 12\tabcolsep) * \real{0.2405}}
  >{\raggedleft\arraybackslash}p{(\linewidth - 12\tabcolsep) * \real{0.0633}}
  >{\raggedleft\arraybackslash}p{(\linewidth - 12\tabcolsep) * \real{0.1392}}@{}}
\toprule\noalign{}
\begin{minipage}[b]{\linewidth}\raggedright
Population
\end{minipage} & \begin{minipage}[b]{\linewidth}\raggedleft
Gain
\end{minipage} & \begin{minipage}[b]{\linewidth}\raggedleft
Loss
\end{minipage} & \begin{minipage}[b]{\linewidth}\raggedleft
Percentage gaining
\end{minipage} & \begin{minipage}[b]{\linewidth}\raggedleft
Percentage losing
\end{minipage} & \begin{minipage}[b]{\linewidth}\raggedleft
NIE
\end{minipage} & \begin{minipage}[b]{\linewidth}\raggedleft
\(P_{med}\)
\end{minipage} \\
\midrule\noalign{}
\endhead
\bottomrule\noalign{}
\endlastfoot
A & 5 & --- & 100\% & 0\% & 5 & 1.00 \\
B & 14 & 4 & 50\% & 50\% & 5 & 0.50 \\
C & 26 & 2 & 25\% & 75\% & 5 & 0.25 \\
\end{longtable}
}

\apatablenoteskip

\begin{apafloatnote}

\emph{Note}. The~three hypothetical populations are adapted from Tofighi
(2026d, Table 1). Gains and losses are expressed in outcome units. No
individual experiences a tie.

\end{apafloatnote}

\end{minipage}

\par\endgroup
\end{table}

\subsection{Theoretical Properties}\label{sec-scale-invariance}

\Needspace{3\baselineskip}

The following theorem, also proved in Tofighi
(\citeproc{ref-tofighi2026mediatedshift}{2026d}), states when
\(P_{med}\) is invariant.

\begin{theorem}[Invariance Under Strictly Increasing
Transformations]\protect\hypertarget{thm-invariance}{}\label{thm-invariance}

\(P_{med}\) is invariant under any transformation of the outcome that is
strictly increasing on a set containing both nested outcomes.
\emph{(Proof in Supplementary Appendix A.)}

\end{theorem}

\begingroup\spaceskip=.25em plus .13em minus .10em\pretolerance=-1\tolerance=5000

Applying the same strictly increasing transformation to both nested
outcomes preserves the order of distinct values and leaves equal values
tied, keeping each pairwise score unchanged. Researchers can therefore
compare values of \(P_{med}\) across strictly increasing recodings of
the same outcome. Coarsening, such as dichotomizing recall, is not a
strictly increasing transformation because distinct outcome values
receive the same coded value; the resulting ties can change \(P_{med}\).
Fitting the outcome model on another scale can change the estimate even
when the transformation preserves the estimand. In the imagery
experiment, the estimated NIE varied by more than three orders of
magnitude across Box--Cox transformations of recall scores, whereas
estimates of \(P_{med}\) remained within 0.03 of the estimate on the
original recall scale (Supplementary Figure S7). Much of the variation
in the estimated NIE reflected differences in measurement units. To
estimate the partially standardized NIE, we divided the estimated
coefficient product by the sample standard deviation of the transformed
recall scores across all students. The estimated partially standardized
NIE ranged from 0.53 to 0.63.\looseness=-1\par\endgroup

\(P_{med}\) is collapsible across covariate strata. Averaging the
stratum-specific values over the covariate distribution in the target
population gives the marginal value. The two potential mediator values
can be dependent in the pooled population even when \(M(1)\) and
\(M(0)\) are independent within each stratum of a prognostic covariate.
For outcomes with three or more ordered values, adding a covariate that
predicts the outcome can change the value of \(P_{med}\) identified
under A5, because A5 then conditions on a different set of covariates.
The value can change even without confounding and with the NIE
unchanged. When comparing estimates based on conditional independence,
use a common set of covariates and report the target population.

\section{Identification}\label{sec-identification}

The NIE uses the means of two nested outcomes. For an outcome with three
or more ordered values, the probability of mediated shift, \(P_{med}\),
generally also depends on how the two nested outcomes are paired for the
same individual. We give one set of assumptions sufficient to identify
\(P_{med}\) from observed data.

\begin{itemize}
\tightlist
\item
  \protect\phantomsection\label{asm-a1}{(A1) Single-world ignorability.}
  A1(i) \emph{Joint treatment exchangeability.} Given \(C\), treatment
  assignment is independent of the pair \(\{Y(x,m), M(x)\}\). A1(ii)
  \emph{Mediator--outcome exchangeability within treatment arms.} Among
  individuals assigned to treatment condition \(x\), \(Y(x,m)\) is
  independent of the observed mediator given \(C\). Both conditions
  apply for \(x \in \{0,1\}\) and every \(m\) in the mediator support.
  Randomization supports A1(i). Researchers must justify the
  mediator--outcome condition separately.
\item
  \protect\phantomsection\label{asm-a2}{(A2) Cross-world independence.}
  \emph{Pairwise A2.} Given \(C\), \(Y(x,m)\) is independent of each
  potential mediator value, \(M(0)\) and \(M(1)\), separately.
  \emph{Joint A2.} Given \(C\), \(Y(x,m)\) is independent of the pair
  \(\{M(0), M(1)\}\). Both statements apply for \(x \in \{0,1\}\) and
  every \(m\) in the mediator support. The usual identification argument
  for the NIE uses pairwise A2. Our identification strategy for
  \(P_{med}\) uses joint A2, which requires separate justification even
  without treatment-induced mediator--outcome confounding.
\item
  \protect\phantomsection\label{asm-a3}{(A3) Consistency.} The observed
  mediator and outcome satisfy \(M=M(X)\) and \(Y=Y(X,M)\). These
  equalities presuppose well-defined treatment conditions and mediator
  values. We use \emph{nested consistency} to mean that if \(M(x')=m\),
  then \(Y(1,M(x'))=Y(1,m)\).
\item
  \protect\phantomsection\label{asm-a4}{(A4) Positivity.} A4(i)
  \emph{Treatment positivity.} Both treatment conditions must occur with
  positive probability given \(C\). A4(ii) \emph{Directional mediator
  overlap.} For almost every value of \(C\), any set of mediator values
  that has zero probability under treatment must also have zero
  probability under control.\footnote{A set of mediator values is
    \emph{measurable} if the mediator distributions under treatment and
    control assign a probability to the set. Examples include intervals
    for a continuous mediator and groups of categories for a discrete
    mediator.} Directional mediator overlap is called \emph{absolute
  continuity}, written \(F_{M\mid X=0,C}\ll F_{M\mid X=1,C}\). The
  symbol \(\ll\) means ``is absolutely continuous with respect to.''
  Sparse cells may signal limited overlap. Shared ranges alone can
  conceal violations (Supplementary Appendix F.4).
\item
  \protect\phantomsection\label{asm-a5}{(A5) Cross-world coupling
  independence.} A5(i) \emph{Mediator coupling.} The two potential
  mediators are independent given \(C\). A5(ii) \emph{Off-diagonal
  outcome coupling.} When the mediator values differ, \(Y_1\) and
  \(Y_0\) are independent given both values and \(C\), with treatment
  held at \(1\). Under the stated identification assumptions, including
  A5, the probability of superiority \(A\) for independent draws from
  the two nested outcome distributions equals the same-person
  \(P_{med}\) within each stratum. When the mediator values coincide,
  nested consistency implies that the two potential outcomes are
  identical. Independent draws from the same conditional outcome
  distribution are equally likely to yield a gain or a loss. Because
  ties receive a score of one half, the expected score remains 0.5.
  Independent draws can nevertheless underestimate the probability of a
  tie and overestimate the probability of strict benefit.
\end{itemize}

\begingroup\spaceskip=.25em plus .13em minus .10em\pretolerance=-1\tolerance=5000

We call the mediator discrete if both potential mediators lie, with
probability one, in a common countable set across covariate strata. For
almost every \(C\), A1, joint A2, A3, and A4 then identify the
conditional distribution of each nested outcome at each mediator pair
with positive conditional probability. Let \(m_j\) denote a value of
\(M(j)\), \(j\in\{0,1\}\).
\protect\phantomsection\label{nested-form}{When the mediator is not
discrete, we assume that, for almost every pair \((m_1,m_0)\) given
\(C\), the conditional distribution of \(Y_j\) given both mediator
values and \(C\) equals that of \(Y\) given \(X=1\), \(M=m_j\), and
\(C\).}\footnote{Supplementary Appendix F.2 gives a sufficient condition
  for substituting \(M(j)\) for \(m\). On a single event of probability
  one, \(Y(1,m)=f(m,U)\) for every \(m\), where \(f\) is jointly
  measurable and \(U\) is independent of the mediator pair given \(C\).}
For a continuous mediator, fixed-mediator assumptions alone need not
imply equality with the treated-arm conditional distribution
(Supplementary Appendix F.1). The NIE requires only the two nested
means. We average each conditional mean over the joint distribution of
the corresponding mediator and \(C\).\looseness=-1\par\endgroup

\begingroup\spaceskip=.25em plus .13em minus .10em\pretolerance=-1\tolerance=5000

For a binary outcome with \(1\) favorable,
\(P_{med}=\tfrac12+\tfrac12\,\psi_{\mathrm{NIE,RD}}\) for every pairing
of the two nested outcomes. For a discrete mediator, A1, pairwise A2,
A3, and A4 identify \(P_{med}\) without A5. When the mediator is not
discrete, we also assume that, for each \(j\) and almost every \(m\)
given \(C\),
\begingroup\thickmuskip\thinmuskip\(\Pr(Y_j=1\mid M(j)=m,C)=\Pr(Y=1\mid X=1,M=m,C)\)\endgroup.
The risk-difference NIE equals \(\Pr(Y_1=1)-\Pr(Y_0=1)\). Individuals
for whom \(Y_1=Y_0=1\) contribute equally to both probabilities. Their
contributions cancel, leaving the probability of strict benefit,
\(B=\Pr(Y_1=1,Y_0=0)\), minus the probability of harm,
\(P_{\text{harm}}=\Pr(Y_1=0,Y_0=1)\). The marginal probabilities
therefore determine \(B-P_{\text{harm}}\) but generally do not determine
either probability separately.\looseness=-1\par\endgroup

\begingroup\spaceskip=.25em plus .13em minus .10em\pretolerance=-1\tolerance=5000

Observed data cannot establish A1(ii), A2, or A5. In the additive
Gaussian model, we vary the \emph{residual correlation} \(\rho\) between
the mediator and outcome errors given \(C\). The observed regressions do
not identify \(\rho\). Varying \(\rho\) models departures from
mediator--outcome exchangeability within treatment arms (A1(ii)) and
pairwise A2. Joint A2 can fail even when pairwise A2 holds. Varying
\(\rho\) does not address this possibility. We relax A5 separately to
assess whether losses could outnumber gains. Let \(\rho_M\) denote the
correlation between \(M(1)\) and \(M(0)\) given \(C\). For distinct
mediator values, let \(\rho_Y\) denote the correlation between outcome
errors given both mediator values and \(C\) at fixed treatment (omitting
\(C\) in unadjusted models). The supplementary section ``Formal
Assumptions and Identification'' gives the assumptions in notation and
the argument for point identification.\looseness=-1\par\endgroup

\makeatletter\if@twocolumn\else
\AddToHook{para/begin}[pmedwrap]{\spaceskip=0.22em plus .13em minus .08em\pretolerance=-1\tolerance=5000\looseness=-1\relax}
\fi\makeatother

\section{Estimation and Inference}\label{sec-inference}

\subsection{Linear Models With and Without Treatment-by-Mediator
Interaction}\label{sec-estimation}

\begingroup\spaceskip=.25em plus .13em minus .10em\pretolerance=-1\tolerance=5000

We code the control and treatment conditions as \(0\) and \(1\),
respectively. We regress the mediator on treatment and the outcome on
treatment and the mediator. Both linear regression models include the
pretreatment covariates required for identification. We use the same
fitted models to estimate the NIE and the probability of mediated shift,
\(P_{med}\). We hold treatment fixed at \(x\) in the outcome model as
the mediator distribution shifts from control to treatment. Following
Tofighi (\citeproc{ref-tofighi2026mediatedshift}{2026d}), we express
both measures within covariate strata, with higher outcome values
indicating more favorable outcomes.\looseness=-1\par\endgroup

\begin{proposition}[Inverse Probit Relationship Between the Probability
of Mediated Shift and the Natural Indirect
Effect]\protect\hypertarget{prp-inverse-probit}{}\label{prp-inverse-probit}

Consider a linear single-mediator model with normally distributed
errors, with or without a treatment-by-mediator interaction. For
treatment held at \(x\in\{0,1\}\) and covariates \(C=c\), let
\(D_x=Y(x,M(1))-Y(x,M(0))\) denote the individual mediated shift. The
conditional mean of \(D_x\) is the natural indirect effect
\(\psi_{\mathrm{NIE}}(x\mid c)\). The conditional standard deviation of
\(D_x\), \(\sigma_{D_x}(c)=\operatorname{SD}(D_x\mid C=c)>0\), measures
how much individual shifts vary within the same covariate stratum. Under
the assumptions for treatment level \(x\) in Supplementary Appendix I,
\[
P_{med}(x\mid c)=\Phi\!\left(\frac{\psi_{\mathrm{NIE}}(x\mid c)}{\sigma_{D_x}(c)}\right).
\] Equivalently, the probit of the probability of mediated shift is \[
\Phi^{-1}\!\left\{P_{med}(x\mid c)\right\}
=\frac{\psi_{\mathrm{NIE}}(x\mid c)}{\sigma_{D_x}(c)},
\] where \(\Phi^{-1}\) is the standard normal quantile function.
Supplementary Appendix I gives the proof.

\end{proposition}

\begingroup\spaceskip=.25em plus .13em minus .10em\pretolerance=-1\tolerance=5000

Because \(\Phi\) is strictly increasing and \(\Phi(0)=0.5\), the
probability of mediated shift is above, equal to, or below \(0.5\)
precisely when the conditional NIE is positive, zero, or negative,
respectively. For a population summary, average the conditional
probabilities and the conditional NIEs separately over the target
covariate distribution. If the mean or variance of the shift varies
across strata, the pooled distribution need not be normal. We omit \(c\)
when applying
\hyperref[prp-inverse-probit]{Proposition~\ref*{prp-inverse-probit}} to
the two linear models.\looseness=-1\par\endgroup

\subsubsection{Additive Model With Normally Distributed
Errors}\label{additive-model-with-normally-distributed-errors}

We write the additive linear model as \[
\begin{aligned}
M &= \beta_0 + \beta_1 X + \boldsymbol{\beta}_C^\top C + \varepsilon_M, \\
Y &= \theta_0 + \theta_1 X + \theta_2 M + \boldsymbol{\theta}_C^\top C + \varepsilon_Y.
\end{aligned}
\]

\begingroup\spaceskip=.25em plus .13em minus .10em\pretolerance=-1\tolerance=5000

Within each covariate stratum, \(\beta_1\) is the mean mediator value
under treatment minus that under control. Because the additive linear
model excludes a treatment--mediator interaction, a one-unit increase in
the mediator corresponds to the same change \(\theta_2\) in the expected
outcome under either treatment level. Identification of the NIE does not
require equal slopes (\citeproc{ref-imai2010}{Imai et al., 2010, pp.
57--58}). The mediator and outcome errors have mean zero and positive
variances \(\sigma_M^2\) and \(\sigma_Y^2\), respectively. Under
\hyperref[prp-inverse-probit]{Proposition~\ref*{prp-inverse-probit}},
each nested outcome has conditional variance
\(\theta_2^2\sigma_M^2+\sigma_Y^2\). The mediated shift has twice the
conditional variance of each nested outcome,
\(\sigma_{D_x}^2=2(\theta_2^2\sigma_M^2 + \sigma_Y^2)\). The two effects
are\looseness=-1\par\endgroup \[
\begin{aligned}
\psi_{\mathrm{NIE}}(x) &= \beta_1\theta_2, \\
P_{med}(x) &= \Phi\!\left(\frac{\beta_1\theta_2}{\sigma_{D_x}}\right).
\end{aligned}
\] Within strata, \(P_{med}\) increases strictly with the NIE divided by
the standard deviation of the mediated shift,
\(\psi_{\mathrm{NIE}}(x)/\sigma_{D_x}\). The standard deviation of the
mediated shift generally differs from the standard deviation of the
observed outcome. If outcome residual variances differ by arm, use
\(\sigma_{Y,x}^2\) in place of \(\sigma_Y^2\). The NIE remains unchanged
across arms, whereas \(P_{med}(1)\) and \(P_{med}(0)\) differ for a
nonzero NIE.

\begingroup\spaceskip=.25em plus .13em minus .10em\pretolerance=-1\tolerance=5000

Researchers can evaluate the closed-form expression for \(P_{med}(x)\)
at the fitted parameters or approximate the plug-in estimate by Monte
Carlo g-computation (\citeproc{ref-pearl2001}{Pearl, 2001};
\citeproc{ref-robins1986}{Robins, 1986}). At each Monte Carlo iteration,
we independently draw \(M(1)\) and \(M(0)\) from their respective fitted
conditional distributions given \(C=c\), consistent with A5(i). When the
simulated mediator values differ, we independently draw \(Y(x,M(1))\)
and \(Y(x,M(0))\) from their respective fitted conditional distributions
given both mediator values and \(C=c\). A5(ii) specifies conditional
independence only when treatment is held at \(x=1\). For \(x=0\), we
additionally assume that \(Y(0,M(1))\) and \(Y(0,M(0))\) are independent
given both potential mediator values and \(C\) whenever
\(M(1)\neq M(0)\). When the mediator values coincide, nested consistency
implies a tie. We therefore assign a score of 0.5. Averaging the
tie-adjusted scores over draws and the target covariate distribution
yields the estimate of \(P_{med}(x)\).\looseness=-1\par\endgroup

\subsubsection{Model With Treatment-by-Mediator
Interaction}\label{model-with-treatment-by-mediator-interaction}

We retain the mediator regression and allow the mediator slope in the
outcome regression to vary by assignment arm through the
\emph{treatment-by-mediator interaction} \(X\cdot M\). \[
\begin{aligned}
M &= \beta_0 + \beta_1 X + \boldsymbol{\beta}_C^\top C + \varepsilon_M, \\
Y &= \theta_0 + \theta_1 X + (\theta_2 + \theta_3 X)M \\
  &\quad + \boldsymbol{\theta}_C^\top C + \varepsilon_Y.
\end{aligned}
\] The coefficient \(\theta_3\) represents the treatment-by-mediator
interaction. Use the same two fitted mediator distributions for both
comparisons. At treatment level \(x\), the mediator slope is
\(\theta_M(x)=\theta_2+\theta_3 x\). Under the assumptions of
\hyperref[prp-inverse-probit]{Proposition~\ref*{prp-inverse-probit}},
the conditional variance of the mediated shift and the two effects are
\[
\begin{aligned}
\sigma_{D_x}^2&=2\{\theta_M(x)^2\sigma_M^2+\sigma_{Y,x}^2\}, \\
\psi_{\mathrm{NIE}}(0)&=\beta_1\theta_2, \\
P_{med}(0)&=\Phi\!\left(\frac{\beta_1\theta_2}{\sigma_{D_0}}\right), \\
\psi_{\mathrm{NIE}}(1)&=\beta_1(\theta_2+\theta_3), \\
P_{med}(1)&=\Phi\!\left(\frac{\beta_1(\theta_2+\theta_3)}{\sigma_{D_1}}\right).
\end{aligned}
\]

\begingroup\spaceskip=.25em plus .13em minus .10em\pretolerance=-1\tolerance=5000

Holding treatment fixed at \(x=0\) instead of \(x=1\) reverses the
direction of the required mediator overlap. Within each covariate
stratum, the treated mediator distribution must then be absolutely
continuous with respect to the control mediator distribution. The
remaining identification requirements differ for the two estimands.
Because the NIE is a difference between expected potential outcomes, its
identification requires conditional means and uses pairwise A2. For a
mediator that is not discrete, we also assume that the conditional mean
of each nested outcome, given its mediator value and \(C\), equals the
observed conditional mean at that mediator value and \(C\) in the arm
held fixed. In contrast, \(P_{med}(x)\) generally depends on the joint
distribution of the two nested outcomes. Our identification strategy
therefore uses joint A2, the nested conditional outcome distributions
given both mediator values and \(C\), A5(i), and the conditional
independence assumption for the treatment level held fixed
(Supplementary Appendix I).\looseness=-1\par\endgroup

We illustrate both models with data from JOBS II. JOBS II randomly
assigned recently unemployed workers to receive an invitation to a
five-session job-search training program or a brief job-search booklet
(\citeproc{ref-vinokurprice1995}{Vinokur et al., 1995}). Workers invited
to the program formed the intervention group, regardless of attendance.
Workers assigned to receive the booklet formed the control group. The
mediator is job-search self-efficacy at approximately two months, and
the outcome is depressive symptoms at six months. Of the 1,745
respondents with complete baseline covariates, 1,290 had both follow-up
scores. Lower depression scores are favorable. We computed \(P_{med}\)
by evaluating \(\Phi\) at the negative of the argument in the preceding
formulas and reported the NIE in depression-score points. Both models
use the same baseline adjustment and account for incomplete follow-up as
described in the supplement.\footnote{With \emph{inverse probability
  weighting}, each respondent with both follow-up scores receives a
  weight equal to the reciprocal of the estimated probability that both
  scores are observed for the respondent.}
\hyperref[tbl-jobs-ii-main]{Table~\ref*{tbl-jobs-ii-main}} reports both
measures for the intervention condition in both models and for the
control condition in the interaction model.

\begin{table}[!tp]
\begingroup

\noindent\begin{minipage}{\linewidth}\apalongtableastabular

\apatablekeep

\setcounter{table}{2}

\refstepcounter{table}%
\makeatletter\def\@currentlabel{3}\makeatother%
\label{tbl-jobs-ii-main}

\apafloattitle{Table 3}

\apafloatcaption{JOBS II Estimates From Additive and Interaction Models}

\addcontentsline{lot}{table}{Table 3. JOBS II Estimates From Additive
and Interaction Models}

\apatablekeepend

{\def\LTcaptype{none} %
\begin{longtable}[]{@{}
  >{\raggedright\arraybackslash}p{(\linewidth - 4\tabcolsep) * \real{0.3333}}
  >{\raggedleft\arraybackslash}p{(\linewidth - 4\tabcolsep) * \real{0.3333}}
  >{\raggedleft\arraybackslash}p{(\linewidth - 4\tabcolsep) * \real{0.3333}}@{}}
\toprule\noalign{}
\begin{minipage}[b]{\linewidth}\raggedright
Outcome model and treatment level
\end{minipage} & \begin{minipage}[b]{\linewidth}\raggedleft
\(P_{med}\) (95\% CI)
\end{minipage} & \begin{minipage}[b]{\linewidth}\raggedleft
NIE in depression-score points (95\% CI)
\end{minipage} \\
\midrule\noalign{}
\endhead
\bottomrule\noalign{}
\endlastfoot
Additive, intervention & 0.5070 {[}0.5021, 0.5135{]} & −0.0151
{[}−0.0294, −0.0045{]} \\
Interaction, intervention & 0.5048 {[}0.5009, 0.5105{]} & −0.0103
{[}−0.0226, −0.0019{]} \\
Interaction, control & 0.5122 {[}0.5037, 0.5228{]} & −0.0270 {[}−0.0512,
−0.0081{]} \\
\end{longtable}
}

\apatablenoteskip

\begin{apafloatnote}

\emph{Note}. The~95\% percentile bootstrap confidence intervals use
10,000 resamples and are provisional because the correspondence between
archived attending cohorts and actual workshops remains unverified.
Within each bootstrap resample, we computed \(P_{med}\) using the
closed-form Gaussian expression. For the additive model and the first
interaction row, we held treatment assignment fixed at the intervention
condition in the outcome model.

\end{apafloatnote}

\end{minipage}

\par\endgroup
\end{table}

\begingroup\spaceskip=.25em plus .13em minus .10em\pretolerance=-1\tolerance=5000

With treatment assignment fixed at the intervention condition in the
outcome model, adding the interaction moved both point estimates closer
to the neutral values, zero for the NIE and \(0.5\) for \(P_{med}\). In
the interaction model, we estimated a larger average reduction in
depression scores and a higher \(P_{med}\) when we held assignment fixed
at the control condition than when we held assignment fixed at the
intervention condition.\looseness=-1\par\endgroup

\Needspace{3\baselineskip}

To construct the provisional confidence intervals, we resampled workshop
attendees in blocks defined by the archived attending cohorts and
resampled controls and nonattendees individually within assignment and
risk strata. The JOBS II archive groups 671 workshop attendees into 43
cohorts, and the correspondence between these cohorts and actual
workshops remains unverified.
\hyperref[tbl-jobs-ii-main]{Table~\ref*{tbl-jobs-ii-main}} compares the
point estimates descriptively. Across the three comparisons, the fitted
probability of a reduction in depressive symptoms through self-efficacy
exceeded the probability of an increase by about 1.0 to 2.4 percentage
points.

\begingroup\spaceskip=.25em plus .13em minus .10em\pretolerance=-1\tolerance=5000

In JOBS II, randomization supports A1(i), whereas A1(ii) requires
separate justification. As a partial check of directional overlap, we
compared the observed ranges of self-efficacy within strata defined by
screening risk and sex. The ranges were similar in the intervention and
control groups, although sparse data restricted comparisons at identical
values of all four covariates (screening risk, sex, baseline depressive
symptoms, and economic hardship). Interpreting the JOBS II estimates of
\(P_{med}(1)\) and \(P_{med}(0)\) as same-person probabilities requires
joint A2, the nested conditional outcome distributions specified in the
Identification section and their counterparts with treatment held at
control (Supplementary Appendix I), A5(i), A5(ii) under intervention,
and conditional independence of \(Y(0,M(1))\) and \(Y(0,M(0))\) given
both mediator values and \(C\) when the mediator values
differ.\looseness=-1\par\endgroup

\hyperref[fig-jobs-assumption-sensitivity]{Figure~\ref*{fig-jobs-assumption-sensitivity}}
summarizes two sensitivity analyses for the additive model with
treatment assignment fixed at the intervention condition in the outcome
model. In the analysis of unmeasured mediator--outcome confounding under
the additive model with normally distributed errors, the NIE reaches
zero and the independent-draw probability (the probability, given
baseline covariates, that a draw from the working outcome distribution
with the mediator following its distribution under intervention is more
favorable than an independent draw from the working outcome distribution
with the mediator following its distribution under control) reaches
\(0.5\) at a residual correlation of \(-0.148\). Within the Gaussian
dependence family, in which, given covariates, the two potential
mediator values are jointly normal, the two outcome errors are jointly
normal, and the two pairs are independent, the estimated average
reduction in depressive symptoms implies that improvement is more likely
than worsening. Varying both cross-world correlations with the fitted
nested outcome distributions held fixed gives estimates of \(P_{med}\)
ranging from \(0.5049\) to \(1\). At the lower endpoint, improvement and
worsening were nearly equally likely. Under the broader class of
pairings in Supplementary Appendix H.2 (not shown in the figure), which
is not restricted to Gaussian dependence, the lower limit for the
estimated \(P_{med}\) is approximately 0.01, and the estimated average
reduction is therefore compatible with worsening being more common than
improvement. The provisional confidence intervals in
\hyperref[tbl-jobs-ii-main]{Table~\ref*{tbl-jobs-ii-main}} quantify
sampling uncertainty for the point estimates. We did not estimate
sampling uncertainty for the endpoints of either sensitivity range. In
the supplement, we compare models and vary assumptions about missing
follow-up scores.

\begin{figure}[!t]

\setcounter{figure}{1}

\refstepcounter{figure}%
\makeatletter\def\@currentlabel{2}\makeatother%
\label{fig-jobs-assumption-sensitivity}

\apafloattitle{Figure 2}

\apafloatcaption{Sensitivity of JOBS II Estimates Under the Additive
Model}

\apafigureskip

\addcontentsline{lof}{figure}{Figure 2. Sensitivity of JOBS II Estimates
Under the Additive Model}

\includegraphics[width=1\linewidth,height=\textheight,keepaspectratio]{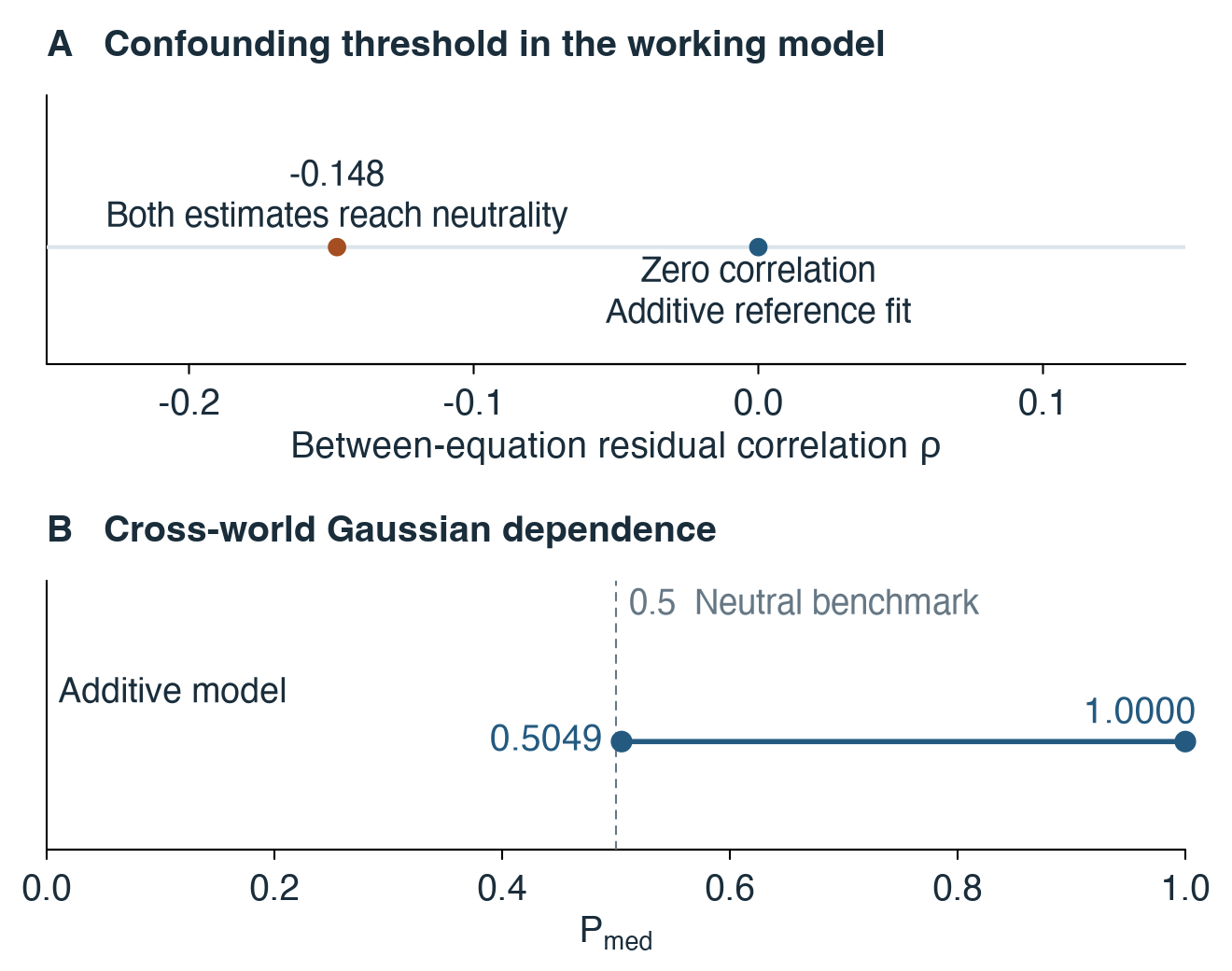}

\begin{apafloatnote}

\emph{Note}. We~held treatment assignment fixed at the intervention
condition in the outcome model. Panel A shows sensitivity to unmeasured
mediator--outcome confounding and marks zero residual correlation and
the correlation at which the NIE reaches zero and the independent-draw
probability reaches \(0.5\). To assess departures from Assumption A5, we
retained joint A2 and held the fitted conditional distributions of the
nested outcomes fixed. Panel B shows the attainable range of \(P_{med}\)
as we vary both cross-world correlations over \([-1,1]\) within the
Gaussian dependence family.

\end{apafloatnote}

\end{figure}

\subsection{Binary Outcome Model}\label{sec-binary-outcome-model}

For a binary outcome coded \(Y=1\) when favorable and \(Y=0\) otherwise,
we model \(\pi(x,m,c)=\Pr(Y=1\mid X=x,M=m,C=c)\) with logistic
regression. With an interaction allowed, the model at \(C=c\) is given
by \[
\begin{aligned}
\operatorname{logit}\{\pi(x,m,c)\}
  &= \theta_0 + \theta_1 x + (\theta_2 + \theta_3 x)m \\
  &\quad + \boldsymbol{\theta}_C^\top c,
\end{aligned}
\] where \(\operatorname{logit}(p)=\log\{p/(1-p)\}\). To compute the
nested risk \(r_{xj}(c)\), hold treatment at \(x\) in the outcome model
and average the predicted probability over the mediator distribution in
arm \(j\) given \(C=c\). \[
r_{xj}(c)=\int \pi(x,m,c)\,\mathrm{d}F_{M\mid X=j,C=c}(m).
\] At \(C=c\), the risk-difference NIE and the probability of mediated
shift are given by \[
\begin{aligned}
\psi_{\mathrm{NIE,RD}}(x\mid c) &= r_{x1}(c)-r_{x0}(c),\\
P_{med}(x\mid c) &= \tfrac12+\tfrac12\{r_{x1}(c)-r_{x0}(c)\}.
\end{aligned}
\] We average each risk over the target covariate distribution. We
assume A1, pairwise A2, A3, and treatment positivity. Given \(C\), the
arm-\(j\) mediator distribution must be absolutely continuous with
respect to the arm-\(x\) mediator distribution. For almost every \(m\)
under the arm-\(j\) mediator distribution given \(C=c\), we require
\(\Pr\{Y(x,M(j))=1\mid M(j)=m,C=c\}=\pi(x,m,c)\), assuming equality of
the nested and observed conditional risks directly when the
fixed-mediator assumptions alone are insufficient. The binary identity
requires no A5.

In the imagery experiment, we coded recall at or above the sample median
as \(Y=1\) and lower scores as \(Y=0\). We fitted a Gaussian regression
model for imagery use and a pooled logistic regression model for high
recall without covariates or a treatment--mediator interaction
(\(\theta_3=0\)). Holding assignment fixed at imagery instruction
(\(x=1\)), we averaged the predicted probabilities of high recall
separately over the fitted distributions of imagery use under repetition
instruction (\(j=0\)) and imagery instruction (\(j=1\)). Identification
of the two nested probabilities relies on A1, pairwise A2, A3, and A4.
Because we modeled imagery use as continuous, we also assumed that, for
each instruction \(j\) and almost every \(m\) under that instruction,
the conditional probability of high recall given \(M(j)=m\) satisfies \[
\begin{gathered}
\Pr\{Y(1,M(j))=1\mid M(j)=m\}\\
{}=\Pr(Y=1\mid X=1,M=m).
\end{gathered}
\] For a binary outcome, these two nested probabilities suffice to
identify \(P_{med}\) without A5.

\subsection{Confidence Intervals and
Sensitivity}\label{confidence-intervals-and-sensitivity}

\begingroup\spaceskip=.25em plus .13em minus .10em\pretolerance=-1\tolerance=5000

We express confidence intervals for the NIE on the outcome scale and
those for \(P_{med}\) on the probability scale. A Wald-type confidence
interval computed directly for \(P_{med}\) can extend beyond
\([0,1]\).\footnote{A two-sided Wald-type interval centers on the
  estimate and extends by a critical value times the estimated standard
  error in each direction. For a 95\% interval based on the normal
  approximation, the critical value is 1.96.} Percentile bootstrap and
MBCO intervals respect the \([0,1]\) bounds, as does a Wald-type
interval computed on the probit scale and transformed by \(\Phi\), which
we did not evaluate. Coverage depends on the model and interval
procedure. For the additive single-mediator model with normally
distributed errors, we adapt MBCO (\citeproc{ref-tofighi2020}{Tofighi \&
Kelley, 2020}) to compare the constrained and unrestricted maximum
likelihoods for each proposed value of \(P_{med}\). The confidence set
consists of the values the likelihood-ratio test does not reject. The
numerical procedure can treat a failed constrained fit as a rejection or
return a search boundary as an interval endpoint (Supplementary Appendix
B).\looseness=-1\par\endgroup

In the additive model,
\hyperref[prp-inverse-probit]{Proposition~\ref*{prp-inverse-probit}}
implies that the null hypothesis \(P_{med}=0.5\) is equivalent to
\(\beta_1\theta_2=0\). The condition \(\beta_1\theta_2=0\) is a
\emph{composite null hypothesis} because multiple combinations of
parameter values yield \(\beta_1\theta_2=0\). Either the treatment slope
in the mediator model is zero (\(\beta_1=0\)), the mediator slope in the
outcome model is zero (\(\theta_2=0\)), or both slopes are zero
(\emph{joint null}). The usual large-sample justification for nominal
coverage applies when at least one coefficient is nonzero, subject to
the regularity conditions in Supplementary Appendix B. We recommend
reporting model fit and convergence diagnostics.

For a favorable event coded as 1,
\(P_{med}=\tfrac12+\tfrac12\,\psi_{\mathrm{NIE,RD}}\). A valid
confidence interval for the risk-difference NIE maps to a confidence
interval for \(P_{med}\) with the same coverage. In the Simulation Study
section, estimated coverage of the percentile bootstrap intervals for
rare binary outcomes fell below 90\% at the two smallest sample sizes.
Although the recorded warnings in the logistic fits were consistent with
separation,\footnote{Complete separation occurs when a linear
  combination of predictors perfectly distinguishes the two outcome
  groups. Under quasi-complete separation, some observations from both
  groups lie on the separating boundary. In either case, some maximum
  likelihood estimates are not finite. The recorded warnings are
  consistent with separation yet neither establish that separation
  occurred nor distinguish complete from quasi-complete separation.} the
warnings did not establish that separation occurred. Supplementary
Appendices E and I give the binary identity and its scope.

Distinguish the number of simulated outcome pairs used to estimate
\(P_{med}\) from the number of bootstrap resamples used to estimate
interval limits. More simulated pairs reduce Monte Carlo error. Report
sensitivity ranges separately from confidence intervals. The confounding
analysis varies the residual correlation between the mediator and
outcome equations. The A5 analysis varies cross-world dependence under
the restrictions stated for each range. A sensitivity range can cross
\(0.5\) even when the confidence interval for \(P_{med}\) excludes
\(0.5\).

\subsection{Software and the Imagery Experiment}\label{sec-software}

The open-source R package \texttt{probmed}
(\citeproc{ref-probmed}{Tofighi, 2026c}) implements estimation and
inference for \(P_{med}\). The software uses Gaussian models for
continuous outcomes and Bernoulli models for binary outcomes. Ordinal
and count models remain to be implemented and validated. Researchers
specify the mediator and outcome regression formulas, the data, and the
names of the treatment and mediator variables. The formula interface
fits both regressions via \texttt{glm()} in R and uses \texttt{medfit}
(\citeproc{ref-medfit}{Tofighi, 2026a}) to extract coefficients and
covariance matrices.

To reproduce the Imagery analysis, download the empirical archive from
the Figshare collection (\citeproc{ref-tofighi2026collection}{Tofighi,
2026b}). Follow the installation instructions in the README file and run
\texttt{refit.R}. The script fits the mediator and outcome models and
computes the point estimates and confidence intervals reported in
\hyperref[tbl-imagery-workflow]{Table~\ref*{tbl-imagery-workflow}}. The
accompanying \texttt{verify.R} script compares the reproduced results
with the archived estimates. The \texttt{model\_checks.R} script
reproduces the model checks and the analyses that adjust for or omit
classrooms.

The supplement details the JOBS II analysis and provisional intervals.

\subsection{Transparency and Openness}\label{sec-transparency}

We reanalyzed existing data and did not preregister the study. All
analyses used R (\citeproc{ref-rcoreteam2026}{R Core Team,
2026}).\footnote{We computed the plug-in estimates of \(P_{med}\) for
  the Imagery experiment using \texttt{probmed} 0.4.1 and
  \texttt{medfit} 0.21.3.9000. We reproduced the plug-in estimates using
  \texttt{probmed} 0.4.2 and \texttt{medfit} 0.21.3.9000. We verified
  the empirical analyses in the Figshare archive using R 4.6.2,
  \texttt{probmed} 0.4.2, \texttt{medfit} 0.21.3, and
  \texttt{RMediation} 1.6.1.} The Figshare collection
(\citeproc{ref-tofighi2026collection}{Tofighi, 2026b}) includes the
Imagery data and code for the pooled and classroom-specific analyses,
the analyses that adjust for or omit classrooms, the model checks, and
both sensitivity plots. The collection also includes the saved results
and reanalysis code for the Gaussian follow-up simulation. A separate
Figshare record (\url{https://doi.org/10.6084/m9.figshare.35494306})
provides code and results for the main simulation study, binary-outcome
analyses of PM, and comparisons of MBCO confidence intervals.

Researchers must obtain the JOBS II data separately
(\citeproc{ref-vinokurprice2006}{Vinokur \& Price, 2006}). With Part~11
of the archived JOBS II data, the code in the collection reproduces the
point estimates in
\hyperref[tbl-jobs-ii-main]{Table~\ref*{tbl-jobs-ii-main}} and, within
simulation error, its bootstrap intervals. The code also reproduces the
cumulative logit and imputation analyses in the supplement and generates
\hyperref[fig-jobs-assumption-sensitivity]{Figure~\ref*{fig-jobs-assumption-sensitivity}}.
The collection excludes individual JOBS II records.

\section{Simulation Study}\label{simulation-study}

We assessed bias in estimates of \(P_{med}\), along with the coverage
and width of the corresponding 95\% confidence intervals. For the
proportion mediated (PM), we calculated the standard deviation of the
estimates and the percentage outside \([0,1]\). For binary outcomes,
equal observed event proportions across treatment groups imply a zero
estimated total effect and an undefined PM. We excluded these samples
only from the PM summaries and retained them when evaluating \(P_{med}\)
and its confidence intervals. We used the ADEMP framework to design and
report the study.\footnote{The \emph{ADEMP} framework specifies the aims
  of the simulation, the data-generating mechanisms, the population
  quantities to be estimated (estimands), the methods compared, and the
  performance measures (\citeproc{ref-morris2019}{Morris et al., 2019}).}
The design and analysis plan were not preregistered.

For binary outcomes, we assessed how the partially standardized indirect
effect varied with outcome prevalence. We defined the effect as
\(\beta_{\mathrm{PS}}=\beta_1\theta_{2,\mathrm{obs}}/\sigma_{Y,\mathrm{marg}}\)
(\citeproc{ref-preacher2011}{Preacher \& Kelley, 2011}). The coefficient
\(\theta_{2,\mathrm{obs}}\) is the mediator slope in the population
linear regression of \(Y\) on treatment and the mediator. We
standardized both the coefficient product and the risk-difference NIE by
the marginal population standard deviation of \(Y\),
\(\sigma_{Y,\mathrm{marg}}\).

\subsection{Design}\label{sec-design}

\begingroup\spaceskip=.25em plus .13em minus .10em\pretolerance=-1\tolerance=5000

For each mechanism and sample size (50, 100, 250, 500, and 1,000), we
simulated 2,000 samples with randomized treatment. Under Mechanism 6,
treatment affected the mediator, but the mediator had no effect on the
outcome (\(\beta_1=0.5,\theta_2=0\)). In an additional simulation
condition, treatment had no effect on the mediator, but the mediator
affected the outcome (\(\beta_1=0,\theta_2=0.4\)). These two conditions
represent the two branches of the composite null. Neither represents the
joint null.\looseness=-1\par\endgroup

We evaluated percentile bootstrap intervals for all seven mechanisms in
\hyperref[tbl-performance]{Table~\ref*{tbl-performance}} and the
additional null condition. We evaluated MBCO intervals for the five
continuous-outcome mechanisms and the additional null condition. We
refitted both models and simulated 5,000 outcome pairs in each of 1,000
bootstrap resamples.

\begingroup\spaceskip=.25em plus .13em minus .10em\pretolerance=-1\tolerance=5000

For both binary outcomes, we used the original random-number streams to
regenerate the simulated samples at all five sample sizes. We reproduced
the archived estimates of \(\beta_{\mathrm{PS}}\) and \(P_{med}\) within
numerical tolerance and those of PM whenever the estimated total effect
was nonzero. At \(N=1,000\), we fitted logistic and probit regression
models to estimate the NIE on the risk-difference scale, with treatment
held at 1. The probit model matched the data-generating model. Within
each sample, we divided both the estimated risk difference and the
ordinary least squares (OLS) coefficient product by the sample standard
deviation of the binary outcome. In a separate analysis across all five
sample sizes, we assessed how the choice of outcome model affected
estimates of PM (Supplementary Appendix B).\looseness=-1\par\endgroup

\begingroup\spaceskip=.25em plus .13em minus .10em\pretolerance=-1\tolerance=5000

We estimated coverage as the proportion of attempted replications whose
intervals contained the reference value of \(P_{med}\), counting
incomplete intervals as noncoverage. For continuous outcomes, we
computed reference values under \hyperref[asm-a5]{Assumption A5} except
in Mechanism 5, where a shared individual slope violates A5(ii). With
2,000 replications, 95\% coverage, and a fixed reference value, the
Monte Carlo standard error of estimated coverage was 0.49 percentage
points (\citeproc{ref-morris2019}{Morris et al., 2019}). The pointwise
band of two standard errors around 95\% (94.03\%--95.97\%) describes
simulation variability (\citeproc{ref-fraser2005}{Fraser et al., 2005};
\citeproc{ref-nguyenduc2017}{Nguyen Duc \& Wolbers, 2017}). It neither
defines acceptable departures from 95\% nor adjusts for multiple
comparisons. The supplement details the simulation and two follow-ups
assessing how Monte Carlo error within resamples affected interval width
and coverage.\looseness=-1\par\endgroup

\subsection{Results}\label{sec-results}

At \(N=250\), estimated bias in \(\hat{P}_{med}\) ranged from −0.001 to
0.004 across the seven mechanisms
(\hyperref[tbl-performance]{Table~\ref*{tbl-performance}}). We applied
no bias correction. Small estimated bias establishes neither
unbiasedness nor efficiency. At \(N=250\), 99\% of PM estimates fell
outside \([0,1]\) under inconsistent mediation (population PM \(=-2\)).
Under null mediation (population PM \(=0\)), about half were negative
(Supplementary Figure S5). Both the population PM and sampling
variability affect these percentages. For the rare binary outcome, 15\%
fell outside \([0,1]\). A few estimated total effects near zero
accounted for much of the variability in PM estimates (\(SD=4.1\)).

\makeatletter\if@twocolumn\else
\AddToHookNext{env/apafloatnote/begin}{\AddToHookNext{para/begin}{\baselineskip=16pt\relax}}
\fi\makeatother

\begin{table}[!tp]
\begingroup

\noindent\begin{minipage}{\linewidth}\apalongtableastabular

\apatablekeep

\setcounter{table}{3}

\refstepcounter{table}%
\makeatletter\def\@currentlabel{4}\makeatother%
\label{tbl-performance}

\apafloattitle{Table 4}

\apafloatcaption{Performance of Point Estimates at \(N = 250\) Across
Seven Data-Generating Mechanisms (2,000 Replications)}

\addcontentsline{lot}{table}{Table 4. Performance of Point Estimates at
\(N = 250\) Across Seven Data-Generating Mechanisms (2,000
Replications)}

\apatablekeepend

{\def\LTcaptype{none} %
\begin{longtable}[]{@{}
  >{\raggedright\arraybackslash}p{(\linewidth - 8\tabcolsep) * \real{0.3699}}
  >{\raggedright\arraybackslash}p{(\linewidth - 8\tabcolsep) * \real{0.2192}}
  >{\raggedright\arraybackslash}p{(\linewidth - 8\tabcolsep) * \real{0.1233}}
  >{\raggedright\arraybackslash}p{(\linewidth - 8\tabcolsep) * \real{0.1233}}
  >{\raggedright\arraybackslash}p{(\linewidth - 8\tabcolsep) * \real{0.1644}}@{}}
\toprule\noalign{}
\begin{minipage}[b]{\linewidth}\raggedright
Mechanism
\end{minipage} & \begin{minipage}[b]{\linewidth}\raggedright
True \(P_{med}\)
\end{minipage} & \begin{minipage}[b]{\linewidth}\raggedright
\(P_{med}\) bias
\end{minipage} & \begin{minipage}[b]{\linewidth}\raggedright
PM \(SD\)
\end{minipage} & \begin{minipage}[b]{\linewidth}\raggedright
PM outside
\end{minipage} \\
\midrule\noalign{}
\endhead
\bottomrule\noalign{}
\endlastfoot
1. Constant-coefficient & 0.55 & 0.001 & 0.17 & 1\% \\
2. Inconsistent & 0.55 & \(-0.001\) & 61.4 & 99\% \\
3. Rare binary & 0.51 & 0.000 & 4.1 & 15\% \\
4. Balanced binary & 0.54 & \(-0.001\) & 1.1 & 3\% \\
5. Heterogeneous slopes & 0.56 & 0.004 & 17.0 & 23\% \\
6. Null & 0.50 & \(-0.001\) & 0.65 & 50\% \\
7. Near-boundary & 0.90 & \(-0.001\) & 0.07 & 14\% \\
\end{longtable}
}

\apatablenoteskip

\begin{apafloatnote}

\emph{Note}. Estimated~bias is the mean of the Monte Carlo estimates of
\(P_{med}\) across replications minus the corresponding reference value.
We calculated each reference value using 2,000,000 simulated pairs of
potential outcomes and rounded the result to four decimal places. The
Monte Carlo standard error of each bias estimate, including the error in
the reference value, was less than 0.0006. Bias entries of \(\pm 0.001\)
were within about two standard errors of zero. PM is the proportion
mediated; PM \(SD\) is the standard deviation of the PM estimates, and
\emph{PM outside} is the percentage of estimates outside \([0, 1]\). For
binary outcomes, both PM summaries exclude samples with equal event
proportions in the two treatment groups. In Mechanisms 2 through 6, a
few replications with an estimated total effect near zero account for
much of the PM \(SD\). The supplement reports percentile bootstrap
coverage and interval width. Both estimates include Monte Carlo error
from simulating outcome pairs within resamples.

\end{apafloatnote}

\end{minipage}

\par\endgroup
\end{table}

\Needspace{3\baselineskip}

\begingroup\spaceskip=.25em plus .13em minus .10em\pretolerance=-1\tolerance=5000

At \(N=1,000\), two thresholds on the same latent outcome yielded
prevalences of 5\% and 50\%. Mean estimates of \(P_{med}\) were 0.51 and
0.54, respectively, indicating more gains than losses at both
thresholds. Corresponding means for \(\beta_{\mathrm{PS}}\) were 0.085
and 0.144. Logistic and probit estimates of the standardized
risk-difference NIE were similar. For both models, the discrepancy from
the partially standardized coefficient product was larger for the rare
outcome (Supplementary Figure S4). Supplementary Appendix E gives the
analytical implication for upsilon
(\citeproc{ref-lachowicz2018}{Lachowicz et al.,
2018}).\looseness=-1\par\endgroup

Estimated coverage of 95\% MBCO intervals remained within the reference
band at all sample sizes under constant-coefficient, inconsistent, and
near-boundary mediation. Coverage exceeded the band on both null
branches at \(N=50\) and only on the \(\theta_2=0\) branch at \(N=100\).
With heterogeneous slopes, estimated MBCO coverage fell below the band
at \(N=100\) (93.95\%), \(N=500\) (93.80\%), and \(N=1,000\) (92.45\%).
At \(N=1,000\), 134 of the 151 intervals that excluded the reference
value lay entirely above it. At \(N=1,000\), estimated coverage
increased from 92.45\% to 92.80\% when we evaluated the same intervals
using the analytic population value instead of the Monte Carlo reference
value. Estimated coverage remained below the reference band at the same
three sample sizes (Supplementary Figure S3 and Section 6.2).

In Mechanism 5, we generated data in which the mediator--outcome slope
was 0.80 for 70\% of individuals and zero for the remaining 30\%. In
estimating \(P_{med}\), we ignored this heterogeneity and fitted a
misspecified additive linear outcome model with normally distributed
errors of constant variance. Under the data-generating model, the
conditional outcome distribution at each treatment level and nonzero
mediator value was a mixture of two normal distributions. The variance
of the mixture increased with the absolute value of the mediator.

Heterogeneity in the mediator--outcome slope also had implications for
identification. Because each individual's slope entered both nested
potential outcomes, the outcomes were dependent conditional on distinct,
nonzero potential mediator values, violating A5(ii). Even with the true
conditional outcome distributions, independently drawing the two
outcomes would yield \(P_{med}=0.5632\), compared with the population
value of 0.5612.

\begingroup\spaceskip=.25em plus .13em minus .10em\pretolerance=-1\tolerance=5000

Under Mechanism 5, the closed-form Gaussian plug-in estimator of
\(P_{med}\) converges to 0.5650, exceeding the population value by
0.0038. Across 2,000 additional samples of size 1,000, estimated MBCO
coverage was 92.6\% for the population value and 94.7\% for the limiting
value of the estimator. The corresponding percentile bootstrap coverage
estimates were 92.7\% and 94.8\%, respectively, using the closed-form
estimate in each resample. For both methods, estimated coverage was 2.1
percentage points lower for the population value. The follow-up
simulation cannot separate the contributions of model misspecification
and the violation of A5(ii) to this difference in
coverage.\looseness=-1\par\endgroup

For the rare binary outcome, estimated percentile bootstrap coverage was
76.85\% at \(N=50\) and 88.45\% at \(N=100\). At \(N=50\), 459 of the
463 intervals that excluded the reference value lay entirely below it
(Supplementary Figure S6, zip plot).\footnote{A zip plot displays
  confidence intervals from simulation replications in rank order, with
  coverage indicated for each interval. The plot shows which intervals
  lie entirely above or entirely below the true value.} Of the 459
intervals, 261 had both limits equal to 0.5, including 169 from samples
in which the outcome did not vary. Logistic regression warnings were
consistent with separation, although none occurred in 236 of the 463
replications with noncoverage, including all 169 with constant outcomes.
At \(N=500\) and 1,000, bootstrap coverage exceeded the reference band
in all seven mechanisms. Monte Carlo error within resamples likely
contributed to the excess. The original bootstrap results therefore
serve as diagnostics and establish neither nominal coverage nor a width
advantage for either method.

Computing \(P_{med}\) in closed form eliminated Monte Carlo error from
simulating outcome pairs. Across both null branches at \(N=250\), 500,
and 1,000, estimated coverage ranged from 94.38\% to 95.32\%. All six
conditions met the prespecified requirements for finite estimates and
valid intervals, and each 90\% exact binomial interval for coverage lay
within 93\%--97\%. Meeting the criterion did not imply exact nominal
coverage. At \(\theta_2=0\) and \(N=1,000\), the 95\% exact binomial
interval for coverage lay entirely below 95\%. Among the 14 additional
conditions evaluated descriptively, coverage reached 98.13\% at
\(\theta_2=0\), \(N=50\).

\begingroup\spaceskip=.25em plus .13em minus .10em\pretolerance=-1\tolerance=5000

In a separate paired evaluation, we shrank resample estimates toward
their mean to subtract the estimated Monte Carlo contribution to
bootstrap variance. The corrected and closed-form procedures met the
agreement criterion for mean interval width in all ten null conditions
and for coverage in seven. At \(\theta_2=0\), coverage agreement was
inconclusive at \(N=100\) and 500 and failed at \(N=250\), where
estimated coverage was 96.405\% for the corrected procedure and 94.750\%
for the closed-form procedure. The 99.75\% confidence interval for the
difference (1.445--1.864 percentage points) lay entirely above the
agreement margin of one percentage point. We retained the original
bootstrap summaries to document the results of the simulation as
conducted. The correction for Monte Carlo error did not consistently
reproduce the coverage obtained using the closed-form estimator across
the null conditions. The corrected procedure met the separate 94\%--96\%
coverage criterion in four of six conditions with \(N\geq250\). At
\(\theta_2=0\), coverage exceeded 96\% at \(N=250\) and the evidence was
inconclusive at \(N=500\). Neither follow-up establishes nominal
coverage for binary outcomes or at the joint
null.\looseness=-1\par\endgroup

\section{Empirical Illustration: Imagery and
Memory}\label{sec-empirical}

We illustrate \(P_{med}\) using eight classroom replications of a memory
experiment (\citeproc{ref-mackinnon2018}{MacKinnon et al., 2018}), whose
data are openly available in the \texttt{RMediation} package
(\citeproc{ref-rmediation}{Tofighi \& MacKinnon, 2011}). Students were
randomly assigned to rehearse 20 words using imagery or repetition. We
asked whether assignment \(X\) affected recall \(Y\) through reported
imagery use \(M\). After the recall task, students rated the extent of
imagery use during word presentation. A causal interpretation requires
the retrospective rating to represent earlier imagery use adequately and
to be unaffected by subsequent recall performance. Randomization applies
to the rehearsal instructions, not to imagery use; \hyperref[asm-a3]{A3}
also requires a well-defined intervention on imagery use.

We hold the rehearsal instruction fixed at imagery and compare two
potential recall scores for the same student. The first corresponds to
the student's imagery use under imagery instruction and the second to
the student's imagery use under repetition instruction. \(P_{med}\) is
the probability that the first score exceeds the second plus half the
probability of a tie. We use
\hyperref[asm-a1]{A1}--\hyperref[asm-a5]{A5} to identify the same-person
comparison, treating A5 as a benchmark before relaxing A5.

\begingroup\widowpenalty=10000\relax

Because the pooled models omit pretreatment covariates and classroom
indicators, the identification assumptions must hold without
conditioning on covariates or classroom. For example, if classrooms
differ in imagery use under both instructions, the two potential imagery
ratings can be dependent in the pooled population, violating A5(i), even
when the potential ratings are independent within each classroom. The
available data contain a classroom identifier and a retrospective rating
of repetition use, alongside treatment, imagery, and recall, with no
measures of baseline memory or imagery ability. The repetition rating
concerns behavior during the assigned task and cannot serve as a
pretreatment adjustment variable.

\par\endgroup

Both treatment arms occur in every classroom. In the pooled data, every
observed imagery rating (1 to 9) occurs in both arms, although only 3 of
the 188 treated participants reported an imagery rating of 1 or 2.
Within classrooms, 41 of the 144 treatment-by-imagery cells are empty,
including 26 in the treated arm. Empty cells in a finite sample indicate
limited observed support and do not by themselves establish a structural
violation of positivity (\hyperref[asm-a4]{A4}).

\subsection{Recall in Words and High
Recall}\label{recall-in-words-and-high-recall}

\begingroup\spaceskip=.25em plus .13em minus .10em\pretolerance=-1\tolerance=5000

We treated the nine-point imagery rating and the number of words
recalled as continuous and fitted an additive linear model with a single
mediator and normally distributed errors. For recall measured in words,
we assumed joint A2 and both parts of A5. We further assumed that, given
both potential imagery ratings, each potential recall score followed the
observed distribution of recall under imagery instruction at the
corresponding rating. Under A5(ii), the two scores are conditionally
independent when the ratings differ. Equal ratings imply the same
potential score and hence a tie.\looseness=-1\par\endgroup

\begingroup\spaceskip=.25em plus .13em minus .10em\pretolerance=-1\tolerance=5000

Using \texttt{probmed}, we simulated 10,000 pairs of recall scores to
estimate \(P_{med}\) and 10,000 pairs for each of 1,000 coefficient
draws to construct the parametric percentile bootstrap interval. For the
MBCO interval, we used the constraint in Supplementary Equation S1. For
the nonparametric percentile bootstrap, we resampled complete student
records with replacement (4,000 resamples for the NIE interval and
100,000 for model checks).\looseness=-1\par\endgroup

Among the 369 students, the estimated NIE was 2.12 words, or 98\% of the
estimated total effect
(\hyperref[tbl-imagery-workflow]{Table~\ref*{tbl-imagery-workflow}}).
Under A1--A5 and the fitted Gaussian model, the estimated probability
that a student would recall more words through the change in imagery use
was \(0.68\). The continuous model assigns zero probability to ties
under A5, although two word counts can coincide. We cannot observe both
potential scores for any student.

\begin{table}[!tp]
\begingroup

\noindent\begin{minipage}{\linewidth}\apalongtableastabular

\apatablekeep

\setcounter{table}{4}

\refstepcounter{table}%
\makeatletter\def\@currentlabel{5}\makeatother%
\label{tbl-imagery-workflow}

\apafloattitle{Table 5}

\apafloatcaption{Estimates and Confidence Intervals for the Imagery
Experiment}

\addcontentsline{lot}{table}{Table 5. Estimates and Confidence Intervals
for the Imagery Experiment}

\apatablekeepend

{\def\LTcaptype{none} %
\begin{longtable}[]{@{}
  >{\raggedright\arraybackslash}p{(\linewidth - 6\tabcolsep) * \real{0.2143}}
  >{\raggedleft\arraybackslash}p{(\linewidth - 6\tabcolsep) * \real{0.2857}}
  >{\raggedleft\arraybackslash}p{(\linewidth - 6\tabcolsep) * \real{0.2857}}
  >{\raggedright\arraybackslash}p{(\linewidth - 6\tabcolsep) * \real{0.2143}}@{}}
\toprule\noalign{}
\begin{minipage}[b]{\linewidth}\raggedright
Estimate
\end{minipage} & \begin{minipage}[b]{\linewidth}\raggedleft
Point estimate
\end{minipage} & \begin{minipage}[b]{\linewidth}\raggedleft
95\% CI
\end{minipage} & \begin{minipage}[b]{\linewidth}\raggedright
Interval method
\end{minipage} \\
\midrule\noalign{}
\endhead
\bottomrule\noalign{}
\endlastfoot
NIE (words recalled) & 2.12 & {[}1.53, 2.75{]} & Nonparametric
percentile bootstrap \\
Probability of mediated shift & 0.68 & {[}0.64, 0.72{]} & Asymptotic
MBCO \\
\end{longtable}
}

\end{minipage}

\par\endgroup
\end{table}

\begingroup\clubpenalty=10000\spaceskip=.25em plus .13em minus .10em\pretolerance=-1\tolerance=5000

Each limit of the 95\% parametric percentile bootstrap interval for
\(P_{med}\) differed by less than 0.01 from the corresponding MBCO
limit. All three intervals assume independence among students within and
across classrooms. To assess whether differences across classrooms
affected the point estimates, we added classroom indicators to both
regression models. The estimated NIE decreased from 2.12 to 2.08 words,
whereas both closed-form estimates of \(P_{med}\) rounded to 0.68. When
we fitted the models separately for each classroom, simulation-based
plug-in estimates of \(P_{med}\) ranged from 0.62 to 0.73, favoring
gains in all eight classrooms (supplementary materials). Although
classroom indicators allow mean imagery use and recall to vary across
classrooms, residuals within classrooms may still be
correlated.\looseness=-1\par\endgroup

\begingroup\spaceskip=.25em plus .13em minus .10em\pretolerance=-1\tolerance=5000

We assessed normality, equality of mediator variances, linearity, and
the interaction between instruction and imagery use (supplementary
materials). Mediator residuals departed from normality and varied more
under repetition (\emph{SD} = 2.79) than under imagery (\emph{SD} =
1.80). In the additive model, replacing the fitted normal distributions
with observed ratings and outcome residuals changed \(\hat{P}_{med}\) by
less than 0.01. Although the two point estimates were similar, their
agreement does not establish that the MBCO confidence interval attains
its nominal coverage. The MBCO procedure used in this analysis assumes
normally distributed mediator errors with equal variances across
instruction groups.\looseness=-1\par\endgroup

We held instruction fixed at imagery. Allowing the slope of recall on
imagery use to differ by instruction yielded an estimated NIE of 2.59
words, 95\% nonparametric percentile bootstrap CI {[}1.60, 3.70{]}, and
\(\hat{P}_{med}=0.71\), 95\% CI {[}0.64, 0.77{]}. We then allowed both
linear and quadratic coefficients to differ by instruction and averaged
over the observed ratings. The estimated NIE was 2.04 words, 95\% CI
{[}0.18, 3.93{]}, and \(\hat{P}_{med}=0.67\), 95\% CI {[}0.52, 0.77{]}.
The point estimates favored gains in both models, which yielded wider
nonparametric percentile bootstrap intervals than the additive model
({[}1.54, 2.75{]} for the NIE and {[}0.63, 0.73{]} for \(P_{med}\) in
100,000 resamples).

Few students under imagery instruction reported the low imagery ratings
common under repetition instruction. Consequently, the limited overlap
between the two groups at low imagery ratings increased the reliance on
the assumed form of the outcome model. The additive linear model assumes
that the regression coefficient for imagery use in the model for recall
is the same across instruction groups. This assumption allowed us to use
data from the repetition group to estimate mean recall at low ratings
under imagery instruction. The limited overlap in the observed sample
does not, by itself, establish a violation of the positivity assumption
(A4). Because the quadratic models also replaced fitted normal
distributions with observed rating distributions, we could not isolate
the effect of curvature on interval width. The nonparametric percentile
bootstrap assumes independent students. The model checks cannot
establish whether A1--A5 hold.

\begingroup\spaceskip=.25em plus .13em minus .10em\pretolerance=-1\tolerance=5000

To examine how outcome scaling and dichotomization affect the NIE and
\(P_{med}\), we classified recall at or above the sample median of 12
words as high. Dividing the estimated NIE for word count by the sample
standard deviation of recall scores gave a partially standardized NIE of
\(0.62\). Dividing the logistic coefficient product by the sample
standard deviation of the high-recall indicator gave \(2.47\). The
logistic coefficient product is on the log-odds scale, so the larger
value does not imply a stronger mediated effect. On the risk-difference
scale, the partially standardized NIE for high recall was \(0.52\).

Dichotomizing recall at the sample median creates ties between distinct
scores and can change \(P_{med}\). The invariance result
(\hyperref[thm-invariance]{Theorem~\ref*{thm-invariance}}) applies only
to strictly increasing transformations. Holding the fitted Gaussian
model fixed, we obtained \(\hat{P}_{med}=0.68\) for recall measured in
words and \(\hat{P}_{med}=0.63\) for recall dichotomized at 12
words.\footnote{We applied the cutoff of 12 words to the two fitted
  normal distributions of potential recall scores, holding assignment
  fixed at imagery instruction and allowing imagery use to follow the
  fitted distribution under each instruction. Classifying recall after
  rounding to the nearest whole word corresponds to a cutoff of 11.5 on
  the continuous scale. Both conventions yielded an estimated
  \(P_{med}\) of 0.63 to two decimal places.} Fitting a logistic
regression model for high recall also yielded \(\hat{P}_{med}=0.63\) to
two decimal places. For the logistic model, we estimated \(P_{med}\) by
simulating pairs of binary outcomes from the fitted mediator and outcome
models with assignment held at imagery instruction. Because \(P_{med}\)
equals \(0.5\) plus half the risk-difference NIE for a binary outcome,
the logistic estimate of 0.63 corresponds to a risk-difference NIE of
\(2(0.63) - 1 = 0.26\). The estimated probability of recalling at least
12 words was therefore about 26 percentage points higher under the
imagery-use distribution for imagery instruction than under the
distribution for repetition instruction.\looseness=-1\par\endgroup

For continuous recall,
\hyperref[fig-imagery-assumption-sensitivity]{Figure~\ref*{fig-imagery-assumption-sensitivity}}
illustrates two sensitivity questions. How much mediator--outcome
confounding would erase the estimated improvement (Panel A)? Could
losses outnumber gains if we held the fitted outcome distributions fixed
and changed how we paired recall scores for the same student (Panel B)?

\begin{figure}[!t]

\setcounter{figure}{2}

\refstepcounter{figure}%
\makeatletter\def\@currentlabel{3}\makeatother%
\label{fig-imagery-assumption-sensitivity}

\apafloattitle{Figure 3}

\apafloatcaption{Sensitivity of the Independent-Draw Probability and
\(P_{med}\) for Recall Modeled as Continuous}

\apafigureskip

\addcontentsline{lof}{figure}{Figure 3. Sensitivity of the
Independent-Draw Probability and \(P_{med}\) for Recall Modeled as
Continuous}

{\centering\includegraphics[width=0.85\linewidth,height=\textheight,keepaspectratio]{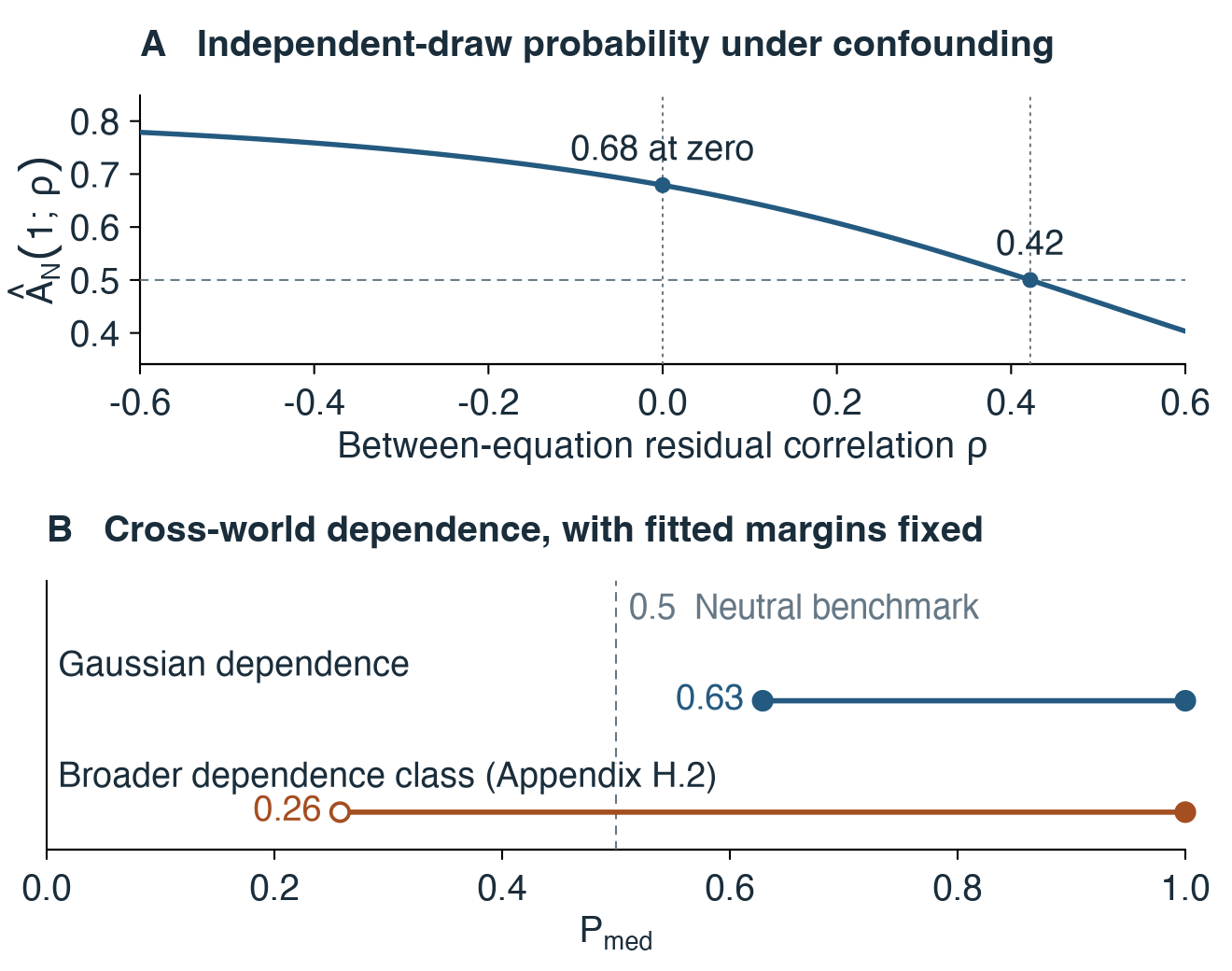}\par}

\begin{apafloatnote}

\emph{Note}. Panel~A shows how the independent-draw probability changes
as the residual correlation between the mediator and outcome equations
varies. The markers indicate the fitted value at zero residual
correlation and the point at which the probability reaches \(0.5\).
Panel B shows the attainable sensitivity ranges for two classes of
cross-world dependence at the fitted margins. Only the broader class in
Supplementary Appendix H.2 extends below \(0.5\). The open circle marks
the excluded lower endpoint for the broader class.

\end{apafloatnote}

\end{figure}

\section{Sensitivity to Unmeasured
Confounding}\label{sensitivity-to-unmeasured-confounding}

Randomizing the rehearsal instruction does not randomize imagery use.
For example, students with better baseline memory may rely more
extensively on imagery and recall more words at a given level of imagery
use. Individual differences in baseline memory could therefore violate
mediator--outcome exchangeability within treatment conditions (A1(ii))
and cross-world independence (A2).

Following Imai et al. (\citeproc{ref-imai2010}{2010}), we assess
sensitivity to unmeasured mediator--outcome confounding by varying the
correlation \(\rho=\operatorname{Cor}(\varepsilon_M,\varepsilon_Y)\)
between the errors in the mediator and outcome equations. Under the
additive linear model, the absence of unmeasured mediator--outcome
confounding implies that \(\rho=0\). We assess sensitivity to departures
from A5 separately.

Under consistency, we observe \(Y(1,M(1))\) for individuals assigned to
treatment. For each fixed mediator value \(m\), A1(i) implies that the
joint distribution of \(M(1)\) and \(Y(1,m)\) is the same across
treatment groups within each covariate stratum. When the mediator is
continuous, A1(i) alone does not guarantee that the joint distribution
remains the same across treatment groups when we replace \(m\) with the
individual's potential mediator value \(M(1)\). We therefore
additionally assume that \[
X\indep\{M(1),Y(1,M(1))\}\mid C.
\] Random assignment supports this stronger exchangeability assumption.
Under the additive linear model, the outcome error has mean zero among
treated individuals within each covariate stratum. By consistency and
exchangeability, the outcome error evaluated at \(M(1)\) also has mean
zero in the population within that stratum.

In contrast, neither treatment group generally provides observations of
\(Y(1,M(0))\). For each hypothesized value of \(\rho\), we therefore
separately assume that the outcome error has mean zero within each
stratum when we evaluate the outcome equation at \(M(0)\) with treatment
held at 1. Taking the difference between the two nested outcome means
yields the stratum-specific NIE,
\(\psi_{\mathrm{NIE}}(1\mid c;\rho)=\beta_1\theta_2(\rho)\)
(Supplementary Appendix C). When the coefficients vary across strata,
the marginal NIE is the average of the stratum-specific products over
the covariate distribution.

To derive the sensitivity formulas, we condition on \(C=c\) and omit
\(c\) from the notation. Within each covariate stratum, let
\(\theta_{2,\mathrm{obs}}\) and \(\sigma_{Y,\mathrm{obs}}\) denote the
mediator coefficient and residual standard deviation, respectively, in
the population linear regression of the outcome on treatment and the
mediator. For \(|\rho|<1\),

\[
\begin{aligned}
\sigma_Y(\rho)
&=\frac{\sigma_{Y,\mathrm{obs}}}{\sqrt{1-\rho^2}},\\
\theta_2(\rho)
&=\theta_{2,\mathrm{obs}}
-\rho\frac{\sigma_Y(\rho)}{\sigma_M},\\
\psi_{\mathrm{NIE}}(1;\rho)
&=\beta_1\theta_2(\rho).
\end{aligned}
\]

Under the preceding assumptions, the observed regression parameters and
a specified value of \(\rho\) determine the NIE. Determining \(P_{med}\)
generally requires additional information about the joint distribution
of the nested outcomes. Consistency and exchangeability identify the
distribution of \(Y(1,M(1))\) from the treated group. For \(Y(1,M(0))\),
however, the additional restriction on the outcome error determines only
the mean. Neither the remaining features of its distribution nor its
dependence on \(Y(1,M(1))\) are generally identified.

To examine how the assumed degree of confounding affects a probability
of superiority, we compare independent draws from two normal
distributions with the corresponding nested outcome means and a common
variance \(v(\rho)\). Let \(\mu_1=E\{Y(1,M(1))\}\). We specify
\(\mu_0(\rho)=\mu_1-\beta_1\theta_2(\rho)\) and
\(v(\rho)=\theta_2(\rho)^2\sigma_M^2+\sigma_Y(\rho)^2\). For independent
draws \(Z_1\sim N\{\mu_1,v(\rho)\}\) and
\(Z_0\sim N\{\mu_0(\rho),v(\rho)\}\), the probability of superiority is

\begin{equation}\protect\phantomsection\label{eq-rho-sens}{
A_{\mathrm N}(1;\rho)=\Pr(Z_1>Z_0)=\Phi\left\{\frac{\beta_1\theta_2(\rho)}{\sqrt{2v(\rho)}}\right\}.
}\end{equation}

We estimate the sensitivity curves by substituting \(\hat\beta_1\),
\(\hat\sigma_M\), \(\hat\theta_{2,\mathrm{obs}}\), and
\(\hat\sigma_{Y,\mathrm{obs}}\) for their respective population
parameters. The specified variance \(v(\rho)\) excludes the covariance
term \(2\theta_2(\rho)\rho\sigma_M\sigma_Y(\rho)\) and may therefore
differ from the variance of \(Y(1,M(1))\) when \(\rho\neq0\)
(Supplementary Appendix C). A second distinction concerns the dependence
between the nested outcomes for the same individual. Even when
\(\rho=0\), the potential mediator values may be dependent, violating
A5(i), or the nested outcomes may remain dependent conditional on
distinct mediator values, violating A5(ii). Consequently,
\(A_{\mathrm N}(1;\rho)\) need not equal \(P_{med}\).

At \(\rho=0\), \(\theta_2(0)=\theta_{2,\mathrm{obs}}\) and
\(\sigma_Y(0)=\sigma_{Y,\mathrm{obs}}\). As \(\rho \to \pm 1\),
\(\sigma_Y(\rho)\) diverges and
\(\theta_2(\rho)\sigma_M/\sigma_Y(\rho) \to \mp 1\). Thus the two terms
in \(v(\rho)\) are asymptotically equal. The independent-draw
probability \(A_{\mathrm N}(1;\rho)\) in
\hyperref[eq-rho-sens]{Equation~\ref*{eq-rho-sens}} therefore converges
to \(\Phi(\mp \beta_1 / (2\sigma_M))\), which equals \(0.5\) only if
\(\beta_1=0\).

In the Imagery experiment, both the estimated NIE and the estimated
independent-draw probability decrease as \(\rho\) increases from
\(-0.6\) to \(0.6\) (Supplementary Figure S1). At \(\rho=0\), the
estimated NIE is \(2.12\) words and the estimated independent-draw
probability is \(0.68\). When \(\rho \approx 0.42\), the estimated
adjusted coefficient of imagery use, \(\hat\theta_2(\rho)\), reaches
zero. The estimated NIE then equals zero and the estimated
independent-draw probability equals \(0.5\)
(\hyperref[eq-rho-sens]{Equation~\ref*{eq-rho-sens}}).

\begingroup\spaceskip=.25em plus .13em minus .10em\pretolerance=-1\tolerance=5000

When would gains and losses be equally likely for individual students?
If the mediator and outcome errors across both worlds are jointly
normally distributed, individual shifts are normally distributed. When
the two nested outcome errors have equal means, the NIE equals
\(\beta_1\theta_2(\rho)\). At \(\rho \approx 0.42\), the estimated NIE
is zero, and symmetry implies that gains and losses are equally likely.
The estimated same-person \(P_{med}\) therefore also reaches \(0.5\).
Under joint normality and equal error means, the same-person and
independent-draw probabilities agree on whether gains or losses are more
likely across values of \(\rho\), although the probabilities can differ
in magnitude. A5 alone does not ensure that individual shifts are
symmetric about the shift mean (Supplementary Appendix
D).\looseness=-1\par\endgroup

\section{Sensitivity to Departures From Assumption
A5}\label{sec-sensitivity-a5}

Could a change in imagery use reduce recall for more students than it
helps, even if the mean improvement through imagery use remains \(2.12\)
words? We hold assignment fixed at imagery instruction and vary how we
pair each student's potential imagery values and, given the two
potential imagery values, the two potential recall scores. We retain
joint \hyperref[asm-a2]{A2} and relax the two independence assumptions
in \hyperref[asm-a5]{A5}.

Previous sensitivity analyses compared potential outcomes under
treatment and control, using an odds ratio for binary outcomes
(\citeproc{ref-ciocanea2025benefit}{Ciocănea-Teodorescu et al., 2025})
and a copula for ordinal outcomes (\citeproc{ref-he2026copula}{He \& Li,
2026}). In our analysis, we use \emph{Gaussian copulas} to vary both
sources of dependence. A Gaussian copula uses the correlation between
two standard normal variables to specify how quantiles from two fixed
marginal distributions are paired. In general, correlation alone does
not specify a coupling, and selecting a copula does not establish joint
A2.

Let \(\rho_M\) denote the correlation between \(M(1)\) and \(M(0)\). For
distinct imagery values, \(\rho_Y\) is the conditional correlation
between outcome errors given both values under imagery instruction. We
specify the joint distribution of each student's two potential recall
scores directly. The correlation \(\rho_Y\) describes how strongly the
scores are related after accounting for the two potential imagery
values. We need not specify how the student would respond at every
imagery level (Supplementary Appendix F.3). Independence of the pair of
potential mediators and the pair of outcome errors preserves the fitted
conditional outcome distributions as the correlations vary
(Supplementary Section 2.2.2, part (a)). When the two potential mediator
values differ with probability one, the mediated shift
\(D = Y(1, M(1)) - Y(1, M(0))\) has mean \(\beta_1\theta_2\) and the
following variance.

\begin{equation}\protect\phantomsection\label{eq-a5-var}{
\begin{gathered}
\sigma_D^2(\rho_M,\rho_Y) = \operatorname{Var}(D) \\ = 2\theta_2^2\sigma_M^2(1-\rho_M)+2\sigma_Y^2(1-\rho_Y), \\
P_{med}(1;\rho_M,\rho_Y) = \Phi\!\left(\frac{\beta_1\theta_2}{\sigma_D(\rho_M,\rho_Y)}\right).
\end{gathered}
}\end{equation}

The expression for \(P_{med}\) in
\hyperref[eq-a5-var]{Equation~\ref*{eq-a5-var}} applies when
\(\operatorname{Var}(D)>0\). When \(\operatorname{Var}(D)=0\), the shift
is constant at \(\beta_1\theta_2\), giving \(P_{med}\) equal to 1, 0, or
0.5 for a positive, negative, or zero shift. Under equal mediator
variances across arms, \(\beta_1=0\) and \(\rho_M=1\) imply
\(M(1)=M(0)\) with probability one. With treatment held fixed, equal
mediator values give the same potential outcome. Thus \(D=0\) with
probability one and \(P_{med}=0.5\). The two realized outcome errors
then coincide and have correlation one when \(\sigma_Y^2>0\), leaving
\(\rho_Y\) for distinct mediator values inapplicable.

\begingroup\spaceskip=.25em plus .13em minus .10em\pretolerance=-1\tolerance=5000

Under the additive model with normally distributed errors and Gaussian
copulas, \(D\) is normal and \(\rho_M=\rho_Y=0\) corresponds to A5. As
either correlation approaches one, the corresponding variance term
vanishes. At a fixed NIE, reducing the variance increases \(P_{med}\)
for a positive NIE and decreases \(P_{med}\) for a negative NIE
(Supplementary Figure S2). A zero NIE gives \(P_{med}=0.5\). If better
baseline memory encourages imagery use under both instructions, the two
potential imagery ratings for the same student could be positively
correlated. Outside the Gaussian dependence family, positive dependence
alone does not imply the same direction of change in \(P_{med}\). For a
Gaussian outcome model with a treatment-by-mediator interaction, Tofighi
(\citeproc{ref-tofighi2026mediatedshift}{2026d}) derives the sensitivity
formula for \(P_{med}\) with treatment held fixed at either value.
Varying the two cross-world correlations preserves the fitted NIE.
Varying the residual correlation in the confounding analysis can change
the NIE itself.\looseness=-1\par\endgroup

We varied each correlation from \(-1\) to \(1\) with the other fixed at
zero (Supplementary Figure S2). With independent potential imagery
values, the estimated probability of mediated shift was \(0.635\) at
\(\rho_Y=-1\) and \(0.68\) at \(\rho_Y=0\), the A5 benchmark. When each
student's two potential recall scores shared the same outcome error
(\(\rho_Y=1\)), the estimate rose to \(0.865\). The estimated average
gain remained \(2.12\) words throughout. Varying \(\rho_M\) instead gave
estimates from \(0.666\) to \(0.696\). The larger coefficient of
\(1-\rho_Y\) in \hyperref[eq-a5-var]{Equation~\ref*{eq-a5-var}} explains
why varying \(\rho_Y\) produced a wider range of estimates than varying
\(\rho_M\).

The fitted distributions differ only in location. At
\(\rho_M=\rho_Y=1\), \(Y(1,M(1)) - Y(1,M(0)) = \beta_1\theta_2 > 0\) and
hence \(P_{med} = 1\).\footnote{Pairing values at the same rank in the
  two distributions is called \emph{comonotonicity}.} At
\(\rho_M = \rho_Y = -1\), \(P_{med} = 0.629\).\footnote{Pairing ranks in
  reverse order across two distributions is called
  \emph{countermonotonicity}.} Across \((\rho_M,\rho_Y)\in[-1,1]^2\),
estimates ranged from \(0.629\) to \(1\).

Outside the Gaussian dependence family, how far can \(P_{med}\) fall? If
we allow all pairings of the two fitted nested outcome distributions,
the sharp lower bound for the probability of a strictly favorable shift
is \(L \approx 0.26\) (\citeproc{ref-makarov1982}{Makarov, 1982}). A
sharp lower bound is the greatest lower bound. For the fitted Gaussian
location shift, we can attain \(L\) without ties by applying the
quantile construction in the proof of Supplementary Proposition H.2
directly to the two nested outcome distributions. Thus \(L\) is also the
minimum of \(P_{med}\) over all marginal pairings.

We next restrict attention to pairings compatible with A1--A4, including
joint A2. We fix the treatment-specific mediator distributions and the
treated outcome distribution at each mediator value. For the continuous
mediator, we retain the conditional nested outcome distributions in part
(a) of Supplementary Section 2.2.2 (Appendix H, condition (iii)).
Supplementary Appendix F explains why fixed-mediator assumptions alone
are insufficient. The resulting range lies within the marginal bounds of
Supplementary Proposition G.1, which is adapted from Tofighi
(\citeproc{ref-tofighi2026mediatedshift}{2026d}). In the finite example
of Supplementary Appendix H.1, also adapted from that manuscript, equal
mediator values force a tie often enough to put both endpoints strictly
inside the marginal bounds.

\begingroup\spaceskip=.25em plus .13em minus .10em\pretolerance=-1\tolerance=5000

For the fitted Gaussian location shift, \(L\) remains the sharp lower
bound for \(P_{med}\) under the retained mediation assumptions
(Supplementary Appendix H, adapted from
\citeproc{ref-tofighi2026mediatedshift}{Tofighi, 2026d}). No compatible
joint distribution gives \(P_{med}=L\). In contrast, the minimum
probability of a strictly favorable shift remains \(L\) under the
retained mediation assumptions (Supplementary Section 5.1). Every
compatible joint distribution under which the probability of a strictly
favorable shift equals \(L\) assigns positive probability to equal
mediator values. Equal mediator values force a tie. Because each tie
contributes half credit, \(P_{med}\) exceeds \(L\). For every other
compatible distribution, the probability of a strictly favorable shift
already exceeds \(L\). The proof of Supplementary Proposition H.2
constructs compatible distributions for which \(P_{med}\) approaches
\(L\) arbitrarily closely. The attainable range is \((L,1]\), with
closure \([L,1]\).\footnote{The greatest lower bound is also called the
  \emph{infimum}. An infimum attained by an admissible distribution is a
  \emph{minimum}. The \emph{closure} of the attainable range includes
  all limiting values; for the Imagery bounds, the closure includes
  \(L\), although no distribution satisfying the retained mediation
  assumptions attains \(L\).} To bring \(P_{med}\) arbitrarily close to
\(L\), we allow the dependence between the two potential outcomes to
vary with the mediator values. Although the mediation assumptions permit
outcome dependence to vary with the mediator values, researchers must
judge whether such dependence is plausible in each
study.\looseness=-1\par\endgroup

Within the Gaussian dependence family, the positive NIE implies that
gains are more likely than losses. When we relax the Gaussian dependence
assumption and retain the mediation assumptions, \(P_{med}\) can take
any value in \((L,1]\), where \(L\approx0.26\). Thus, an estimated
average gain of \(2.12\) words is compatible with losses outnumbering
gains. As with probabilities of causation (\citeproc{ref-tian2000}{Tian
\& Pearl, 2000}), the bounds depend on the available data and the
assumptions about the unobserved joint distribution.

\section{Discussion}\label{sec-discussion}

\begingroup\spaceskip=.25em plus .13em minus .10em\pretolerance=-1\tolerance=5000

When larger outcome values are favorable, a positive NIE indicates an
average gain through the mediator. For outcomes with three or more
ordered values, losses can nevertheless be more likely than gains. Such
a reversal requires an asymmetric distribution of mediated shifts. Sharp
bounds on \(P_{med}\) after relaxing A5 indicate whether the retained
assumptions permit a reversal.

For binary outcomes, a reversal is impossible because the
risk-difference NIE and \(P_{med}\) convey equivalent information
regardless of the dependence between the two nested outcomes. For
continuous outcomes, however, directional agreement can depend on how
the nested outcomes are paired. Under the linear Gaussian model and A5,
within each covariate stratum where the mediated shift \(D\) has
positive variance,
\(P_{med}=\Phi\{\psi_{\mathrm{NIE}}/\operatorname{SD}(D)\}\). Because
\(\Phi\) is strictly increasing and \(\Phi(0)=0.5\), gains are more
likely than losses within each such stratum if and only if the NIE is
positive. The same relation holds for the corresponding estimates, apart
from Monte Carlo error.\looseness=-1\par\endgroup

\begingroup\spaceskip=.25em plus .13em minus .10em\pretolerance=-1\tolerance=5000

Estimated MBCO coverage generally fell within the pointwise reference
band under the additive Gaussian model, although coverage exceeded the
upper limit in some small-sample conditions under the composite null. In
contrast, when the mediator--outcome slope varied across individuals
(Mechanism 5), estimated coverage was below the nominal level of 95\% at
all five sample sizes and below the lower limit of the reference band
(94.03\%) at \(N=100,\ 500,\) and \(1,000\). As the sample size
increased, sampling variability decreased, but the Gaussian estimator
converged to a value above the population value of \(P_{med}\). Both
misspecification of the conditional outcome distribution and the
violation of A5(ii) contributed to the estimator's asymptotic
bias.\looseness=-1\par\endgroup

\subsection{Reporting and
Interpretation}\label{reporting-and-interpretation}

\begingroup\spaceskip=.25em plus .13em minus .10em\pretolerance=-1\tolerance=5000

When mean differences inform decisions, researchers can report the NIE
and \(P_{med}\) with a confidence interval for each. In the Imagery
experiment, for example, we held instruction fixed at imagery and
estimated a mean gain of \(2.12\) words through imagery use (95\%
nonparametric percentile bootstrap CI \([1.53, 2.75]\)). The estimated
probability of mediated shift was \(0.68\) (95\% asymptotic MBCO CI
\([0.64, 0.72]\)). Although recorded word counts can coincide, the
fitted Gaussian model assigns zero probability to ties. Under the fitted
model and identification assumptions, \(P_{med}\) therefore gives the
probability of recalling more words through the change in imagery
use.\looseness=-1\par\endgroup

\begingroup\spaceskip=.25em plus .13em minus .10em\pretolerance=-1\tolerance=5000

Reports should specify the fixed treatment level, favorable direction,
and interval method. For a favorable event coded 1, researchers can
convert the risk-difference NIE estimate and its confidence limits to
the \(P_{med}\) scale by adding 1 to each value and dividing the result
by 2. Confidence intervals quantify sampling uncertainty under the
stated assumptions. Researchers should report sensitivity ranges
separately, identifying the assumptions varied and retained. For each
treatment level, they should indicate whether the NIE range includes
zero and the \(P_{med}\) range includes 0.5, which denotes equally
likely gains and losses.\looseness=-1\par\endgroup

\subsection{Limitations and Future Directions}\label{sec-limitations}

\begingroup\spaceskip=.25em plus .13em minus .10em\pretolerance=-1\tolerance=5000

First, neither treatment randomization nor the adequacy of the fitted
regression models establishes the cross-world assumptions underlying our
identification of the NIE and \(P_{med}\). For binary outcomes, the
assumptions sufficient to identify the risk-difference NIE also suffice
to identify \(P_{med}\). For outcomes with three or more ordered values,
our identification strategy strengthens pairwise cross-world
independence to joint \hyperref[asm-a2]{A2} and imposes both parts of
\hyperref[asm-a5]{A5}. When the mediator distribution has a continuous
component, we also specify the conditional distribution of each nested
outcome given both potential mediator values and baseline covariates.
For the NIE, the corresponding condition involves only the mediator
value for the same treatment arm and baseline covariates.\looseness=-1

A common response function imposes additional restrictions in
conjunction with A5. Suppose \(M(0)\) is continuous given \(C\) and the
response-function representation in Supplementary Proposition F.1 holds.
Under directional overlap (A4(ii)) and both parts of A5, \(M(0)\) and
\(C\) then determine \(Y_0\) almost surely. Under the additional
conditions for the observed outcome in Proposition F.1, the conditional
variance of the observed outcome in the treated arm is zero for almost
every mediator value under the control mediator distribution given
\(C\). We therefore do not assume a common response
function.\looseness=-1

For binary outcomes, identifying \(P_{med}\) does not generally identify
the probability of benefit. Equal increases in the probabilities of
benefit and harm leave both the risk-difference NIE and \(P_{med}\)
unchanged. When both binary mediator values occur with positive
probability in each treatment arm within a covariate stratum, A5(i) and
mediator monotonicity (\citeproc{ref-rubinstein2025}{Rubinstein et al.,
2025}) are incompatible and can imply different probabilities of benefit
for the same observed distribution.\looseness=-1\par\endgroup

Second, we assessed sensitivity to unmeasured mediator--outcome
confounding and departures from A5 separately. Baseline memory, for
example, could confound the association between imagery use and recall
and induce dependence between a student's two potential imagery ratings.
Neither analysis quantifies the joint effect of these departures on the
same-person probability of mediated shift.

The residual correlation analysis in Supplementary Appendix C assumes an
additive single-mediator model with normally distributed errors. When
the mediator and outcome errors across both worlds are jointly normally
distributed and the two nested outcome errors have equal means, the
same-person and independent-draw probabilities agree on whether gains or
losses are more likely, although their magnitudes can differ.

The direction of sensitivity to departures from A5 also depends on the
assumed form of dependence. At the fitted imagery parameter values,
increasing either cross-world correlation while holding the other at
zero increased \(P_{med}\) under Gaussian copulas. Positive dependence
alone does not imply this result. In the supplementary example based on
Tofighi (\citeproc{ref-tofighi2026mediatedshift}{2026d}), the
probability of a gain decreased from 0.68 under independence to 0.60
under positive dependence with the same normal margins. The example does
not establish whether the pairing satisfies the mediation assumptions.

\begingroup\spaceskip=.25em plus .13em minus .10em\pretolerance=-1\tolerance=5000

A population lower bound for \(P_{med}\) above 0.5 implies that gains
are more likely than losses under every joint distribution compatible
with the retained assumptions. Estimated bounds remain subject to
sampling uncertainty. Related bounds concern the probability of benefit
(\citeproc{ref-gabriel2024benefit}{Gabriel et al., 2024};
\citeproc{ref-tian2000}{Tian \& Pearl, 2000}) and the distribution of a
difference given its margins (\citeproc{ref-fan2010}{Fan \& Park, 2010};
\citeproc{ref-makarov1982}{Makarov, 1982}). For finite ordinal outcomes,
Supplementary Proposition G.1 gives the sharp marginal bounds of Lu et
al. (\citeproc{ref-lu2020ordinal}{2020}). For binary mediators, ties at
equal potential mediator values can narrow the attainable range
(Supplementary Appendix H.1). For finite mediator and outcome supports
and finitely many covariate strata, Tofighi
(\citeproc{ref-tofighi2026mediatedshift}{2026d}) derives sharp bounds
allowing simultaneous departures from the specified conditional outcome
distributions and cross-world independence.\looseness=-1\par\endgroup

\begingroup\spaceskip=.25em plus .13em minus .10em\pretolerance=-1\tolerance=5000

Third, all seven data-generating mechanisms assumed a normally
distributed mediator conditional on treatment. Interval performance with
binary mediators remains to be evaluated. Under constant-coefficient
mediation, simulating 5,000 outcome pairs per bootstrap resample
introduced Monte Carlo error with a standard deviation of approximately
0.007 at each sample size. At \(N=1,000\), this error was comparable to
the sampling standard error of 0.008, and the resulting percentile
intervals were approximately one third wider than the MBCO intervals.
The additional variability likely contributed to coverage exceeding the
reference band at large sample sizes. MBCO and bootstrap evaluation of
the closed-form expression avoid this source of error. When a
closed-form expression is unavailable, increasing the number of
simulated pairs per resample reduces Monte Carlo
error.\looseness=-1\par\endgroup

\begingroup\spaceskip=.25em plus .13em minus .10em\pretolerance=-1\tolerance=5000

Fourth, our simulations do not establish interval performance at the
joint null under the additive model (\(\beta_1=\theta_2=0\)). At the
joint null, the gradient of the closed-form expression for \(P_{med}\)
is zero, and the first-order delta method therefore yields a variance
approximation of zero. For binary outcomes, transforming a confidence
interval for the risk-difference NIE yields an interval for \(P_{med}\)
with identical coverage. The finite-sample performance of transformed
risk-difference intervals and intervals based on penalized likelihood
warrants further study, particularly for rare
outcomes.\looseness=-1\par\endgroup

\begingroup\spaceskip=.25em plus .13em minus .10em\pretolerance=-1\tolerance=5000

Fifth, we developed MBCO likelihood-ratio confidence intervals only for
the additive single-mediator model with normally distributed errors
(Supplementary Equation S1). Although \(P_{med}\) is defined for ordinal
and count outcomes, estimation and inference for these outcomes require
further development. Such extensions would allow researchers to analyze
ordered ratings and behavioral counts without
dichotomization.\looseness=-1\par\endgroup

\subsection{Conclusion}\label{conclusion}

\begingroup\spaceskip=.25em plus .13em minus .10em\pretolerance=-1\tolerance=5000

In the Imagery experiment, the estimated mean gain in recall through
imagery use was \(2.12\) words, with \(\hat{P}_{med}=0.68\) under the
fitted model and identification assumptions. To assess sensitivity to
cross-world dependence, we relaxed both parts of A5 while retaining
A1--A4, including joint A2, and the specified nested conditional
distributions. Across the Gaussian dependence family, gains were more
likely than losses. Once we allowed non-Gaussian dependence, the same
estimated mean gain was compatible with more losses than gains. When
mean differences have a substantive interpretation, the NIE quantifies
the average mediated change, whereas \(P_{med}\) indicates which
direction of change, if either, is more
likely.\looseness=-1\par\endgroup

\makeatletter\if@twocolumn\else
\RemoveFromHook{para/begin}[pmedwrap]
\fi\makeatother

\section{References}\label{references}

\protect\phantomsection\label{refs}

\end{document}